\pdfoutput=1
\documentclass[11pt]{amsart}
\usepackage[letterpaper,margin=1in]{geometry}
\usepackage[T1]{fontenc}
\usepackage[utf8]{inputenc}
\usepackage{lmodern}
\usepackage{amsmath,amssymb,amsthm}
\usepackage{microtype}
\usepackage{booktabs}
\usepackage{array}
\usepackage{enumitem}
\usepackage{algorithm}
\usepackage[noend]{algpseudocode}
\usepackage{tikz}
\usetikzlibrary{calc,decorations.pathreplacing,arrows.meta}
\tikzset{
  box/.style={draw=black!70, rounded corners=2pt, align=center, font=\small, inner sep=4pt, fill=white},
  okbox/.style={box, fill=green!10, draw=green!40!black, thick},
  arr/.style={-{Stealth[length=2.2mm]}, thick, black!70},
}
\usepackage{xcolor}
\usepackage[numbers,sort&compress]{natbib}
\usepackage{url}
\usepackage[hidelinks]{hyperref}
\hypersetup{pdftitle={God's Number for the Master Pyraminx is 24},
  pdfauthor={Siddhant Malik, Bhargab B. Bhattacharya}}
\usepackage[capitalise,nameinlink]{cleveref}
\makeatletter\renewcommand{\theHALG@line}{\thealgorithm.\arabic{ALG@line}}\makeatother

\usepackage{aliascnt}
\newtheorem{theorem}{Theorem}[section]
\newcommand{\sharedthm}[2]{\newaliascnt{#1}{theorem}\newtheorem{#1}[#1]{#2}\aliascntresetthe{#1}\crefname{#1}{#2}{#2s}}
\sharedthm{lemma}{Lemma}
\sharedthm{proposition}{Proposition}
\sharedthm{corollary}{Corollary}
\newtheorem*{mainthm}{Main Theorem}
\theoremstyle{definition}
\sharedthm{definition}{Definition}

\newcommand{\Z}{\mathbb{Z}}
\newcommand{\Alt}{\mathrm{A}}
\newcommand{\dH}{d_H}
\newcommand{\GN}{\mathrm{GN}}
\newcommand{\Gt}{\widetilde G}
\newcommand{\St}{\widetilde S}
\newcommand{\id}{\mathrm{id}}
\algrenewcommand\algorithmiccomment[1]{\hfill{\color{black!55}\(\triangleright\) #1}}
\algrenewcommand\algorithmicrequire{\textbf{Input:}}
\algrenewcommand\algorithmicensure{\textbf{Output:}}
\algnewcommand\Analysis[1]{\Statex\textbf{Analysis:} #1}
\algnewcommand\Continue{\textbf{continue}}
\algnewcommand\Break{\textbf{break}}
\newcommand{\Algref}[1]{Algorithm~\ref{#1}}
\newcommand{\Kcw}{K_{\mathrm{cw}}}
\newcommand{\Kmc}{K_{\mathrm{mc}}}
\newcommand{\SF}{\mathsf{SF}}
\newcommand{\CPUtotal}{$566.6$}

\title[God's number for the Master Pyraminx]{God's Number for the Master Pyraminx is 24}

\author{Siddhant Malik}
\author{Bhargab B. Bhattacharya}
\thanks{The work of B.\,B.~Bhattacharya has been supported by the ANRF Prime Minister
Professorship Grant provided to IIEST, Shibpur.}

\makeatletter
\def\@settitle{\begin{center}\baselineskip16\p@\relax\large\bfseries\@title\end{center}}
\def\@setauthors{%
  \begingroup\def\thanks{\protect\thanks@warning}%
  \trivlist\centering\@topsep22\p@\relax\advance\@topsep by -\baselineskip\item\relax
  \begin{tabular}[t]{@{}c@{}}
    {\small Siddhant Malik}\\[1pt]
    \footnotesize Ashoka University\\
    \footnotesize Sonipat, Haryana -- 131\,029, India\\
    \footnotesize\texttt{siddhant.malik\_ug2024@ashoka.edu.in}
  \end{tabular}\hspace{3em}%
  \begin{tabular}[t]{@{}c@{}}
    {\small Bhargab B. Bhattacharya}\\[1pt]
    \footnotesize Indian Institute of Engineering Science and Technology, Shibpur\\
    \footnotesize Howrah -- 711\,103, India\\
    \footnotesize\texttt{bhargab@faculty.iiests.ac.in}
  \end{tabular}%
  \endtrivlist\endgroup}
\makeatother

\date{}

\begin{document}

\begin{abstract}
\noindent
The Master Pyraminx is a four-layer tetrahedral puzzle with approximately $2.17\times10^{17}$
possible positions. We determine its exact God's number to be $24$ outer-block turns, closing the
gap between the previously claimed lower bound of $20$ and upper bound of $26$ for the core
puzzle (xyzzy and B.~Whitmore, \url{https://www.speedsolving.com}, 2019). Equivalently, this determines the diameter
of the Cayley graph of the puzzle's configuration group with respect to the set of outer-block
turns, providing an exact diameter result for a graph with an enormous number of vertices.

An outer-block turn rotates the top one, two, or three layers at a vertex by $120^\circ$ in either
direction. Removing the four tips yields a core puzzle of diameter exactly $20$. Moreover, the
distance of any full position equals the distance of its core plus the number of tips misaligned
with their adjacent corners.

Our upper-bound proof combines group-theoretic decomposition with extensive computer-assisted
search. Following the coset approach used for the Rubik's Cube (Rokicki et al., SIAM J.\ Discrete
Math., 2013), we partition the core positions into $718{,}502{,}400$ cosets of the subgroup generated
by three-layer turns.

For the matching lower bound, we identify a twisted superflip configuration, in which all six middle
edges are flipped in place and all four corners are twisted in the same direction. An exhaustive
computer search establishes that this configuration requires at least $20$ turns in the core
puzzle. Misaligning all four tips then yields a full configuration requiring $24$ turns. Together,
these results establish that every Master Pyraminx position can be solved in at most $24$ turns, and
that this bound is tight.

\end{abstract}

\maketitle
\markboth{Siddhant Malik and Bhargab B. Bhattacharya}{God's number for the Master Pyraminx}

\section{Introduction}\label{sec:intro}

In this paper we prove that every position of the Master Pyraminx can be solved in at most $24$
moves, and that some positions require $24$, where a move turns a block of layers at one vertex by
a third of a turn and the block always contains the vertex. In group-theoretic language, a
combination puzzle of this kind is modelled as a \emph{permutation puzzle}: a finite group $G$ together with a set $S=S^{-1}$ of moves that
generates it \cite{joyner2008,singmaster1981,bandelow1982}. For $g\in G$ let $|g|_S$ be the length
of a shortest word in $S$ that equals $g$. The \emph{God's number} of the puzzle is
\[
\GN(G,S)=\max_{g\in G}|g|_S ,
\]
which is the diameter of the Cayley graph $\mathrm{Cay}(G,S)$, whose vertices are the positions and
whose edges are the moves. Determining it requires an upper bound, that every position can be solved
in at most $N$ moves, and a matching lower bound, a position that cannot be solved in fewer than $N$
moves.

\begin{mainthm}
Every position of the Master Pyraminx can be solved in at most $24$ outer-block turns, and some
positions need exactly $24$. That is, $\GN(\Gt,\St)=24$.
\end{mainthm}

\begin{figure}[!htb]
\centering
\begin{tikzpicture}[x=1cm,y=1cm]
\tikzset{stp/.style={box, text width=11.2cm, align=left, minimum height=1.05cm},
         tag/.style={font=\scriptsize, align=right, anchor=east, text width=2.6cm}}
\node[stp] (s1) at (0,0) {\textbf{Step 1: remove the tips.} Each misaligned tip costs one move.\\
  $\GN(\Gt,\St)=\GN(G,S)+4$ \hfill Proposition~\ref{prop:tips}};
\node[stp, fill=blue!6] (s2) at (0,-1.9) {\textbf{Step 2: two-phase bound.} Classify the cosets of $H$ and compute their depths
  (Algorithms~\ref{alg:coord} and~\ref{alg:p1}).\\
  $14\le\GN(G,S)\le26$; cosets of depth $\le8$ settled \hfill Proposition~\ref{prop:p1}, \eqref{eq:twophase}};
\node[stp, fill=blue!6] (s3) at (0,-3.8) {\textbf{Step 3: close the gap.} Covering lemma, exhaustive search, symmetry
  (Algorithms~\ref{alg:collect}--\ref{alg:check}).\\
  $\GN(G,S)\le20$ \hfill \cref{thm:20}};
\node[stp, fill=orange!10] (s4) at (0,-5.7) {\textbf{Step 4: lower bound.} Exhaustive search of $\SF^{+}$
  (Algorithms~\ref{alg:solve} and~\ref{alg:par}).\\
  $\GN(G,S)\ge20$ \hfill \cref{thm:lb20}};
\node[okbox, text width=11.2cm, align=left] (mt) at (0,-7.4) {\textbf{Main Theorem.} $\GN(G,S)=20$, so $\GN(\Gt,\St)=24$ \hfill Corollary~\ref{cor:gn}};
\node[tag] at (-5.9,0) {\cref{sec:tips}};
\node[tag] at (-5.9,-1.9) {\cref{sec:coset,sec:depth}};
\node[tag] at (-5.9,-3.8) {\cref{sec:cover,sec:search,sec:symmetry,sec:results}};
\node[tag] at (-5.9,-5.7) {\cref{sec:lower}\\(uses \cref{sec:search})};
\draw[arr] (s1) -- (s2); \draw[arr] (s2) -- (s3); \draw[arr] (s3) -- (s4); \draw[arr] (s4) -- (mt);
\end{tikzpicture}
\caption{The flow of the proof: the four steps, the sections that carry them out (left), the
algorithms they use, and the result each step delivers.}\label{fig:plan}
\end{figure}
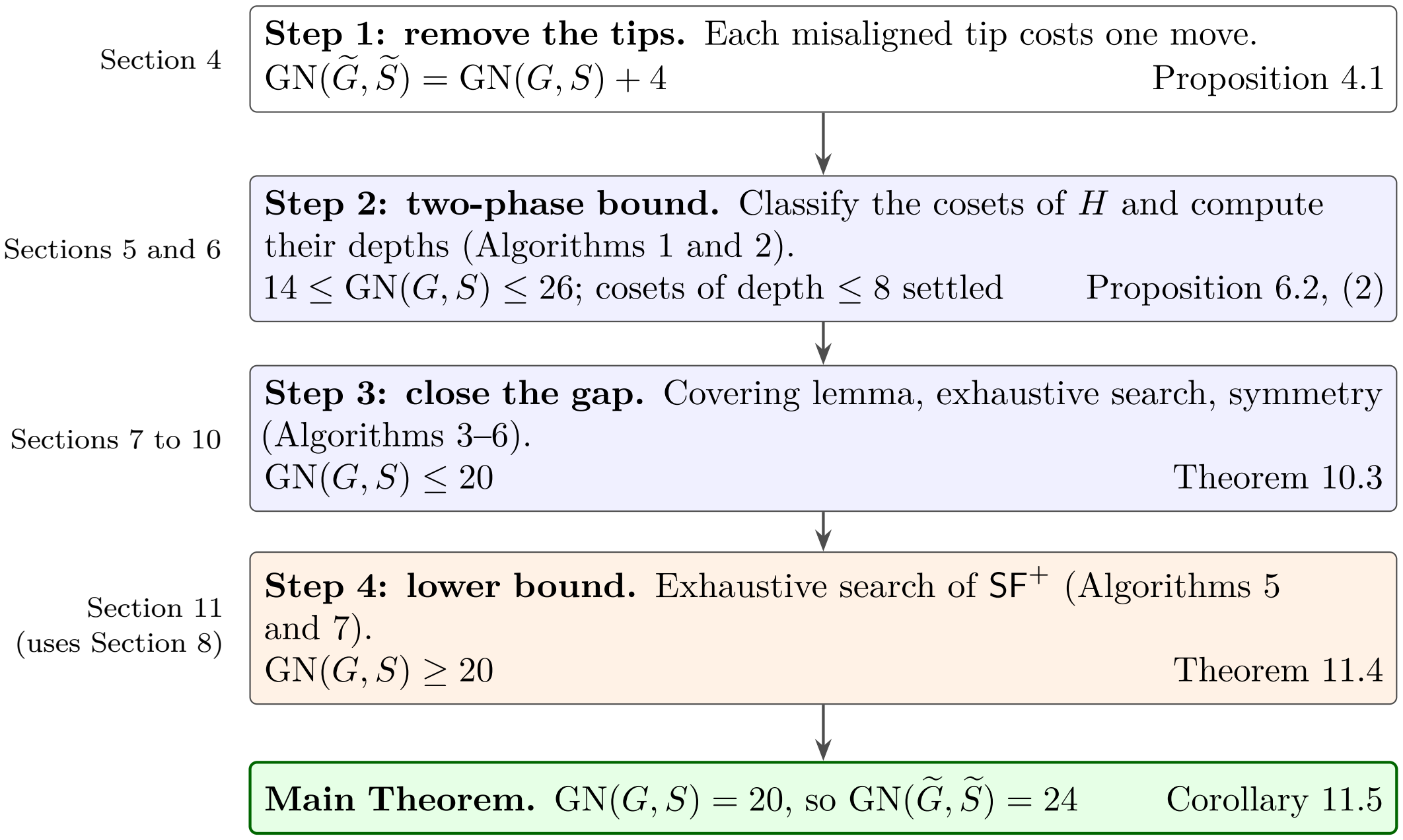

Our method is that by which God's number of Rubik's Cube was determined
\cite{rokicki2013diameter}: partition the positions into the cosets of a well-chosen subgroup and
solve all positions of a coset together. The paper is organised as follows. \Cref{sec:previous}
reviews previous work. \Cref{sec:puzzle} describes the puzzle, fixes the notation, and writes the
puzzle as a permutation group; \cref{sec:tips} shows that the tips can be removed at a cost of one
move each, which leaves a \emph{core} of $2{,}681{,}795{,}837{,}952{,}000$ positions. The
decomposition is based on the subgroup $H$ generated by the wide turns. \Cref{sec:coset} describes
$H$ and its $718{,}502{,}400$ cosets and gives an invariant that identifies the coset of a
position. \Cref{sec:depth} computes, for every coset, the number of moves needed to bring it into
$H$, which gives the bounds $14\le\GN\le26$ for the core. \Cref{sec:cover,sec:search} describe how
all positions of a coset are shown to be solvable in at most $20$ moves: the covering lemma
(\cref{lem:cover}) bounds many positions at once; its bound is evaluated position by position in cosets of depth
$9$ to $11$ and by one layered breadth-first search over $H$ in cosets of depth at least $12$, and an
exhaustive search handles the positions left over. \Cref{sec:symmetry} reduces the
number of cosets by symmetry, and \cref{sec:results} describes the run that proves the upper bound.
\Cref{sec:lower} proves the lower bound and the Main Theorem, and \cref{sec:anatomy} lists the
finite computations the proof depends on and how each was checked. \Cref{fig:plan} shows the four
steps of the proof, the sections and algorithms that carry them out, and the result each step
delivers.

\section{Previous work}\label{sec:previous}

Permutation puzzles have been studied as groups since the appearance of Rubik's Cube
\cite{singmaster1981,bandelow1982,freysingmaster1982,joyner2008}; the group theory and the
algorithms for permutation groups used here are standard
\cite{rotman1995,dixonmortimer1996,seress2003,holt2005,butler1991}. Solving a puzzle through a chain
of subgroups goes back to Thistlethwaite's algorithm for the cube \cite{freysingmaster1982}, and
with two phases to Kociemba's algorithm \cite{kociemba1992,kociembaweb}.

For Rubik's Cube in the half-turn metric, upper bounds of $26$ \cite{kunkle2007,kunkle2009}, $25$
\cite{rokicki2008} and $22$ \cite{rokicki2010twentytwo} preceded the exact value $20$
\cite{rokicki2013diameter}, whose lower bound is Reid's proof that the superflip requires $20$ moves
\cite{reid1995}. The quarter-turn metric is treated in \cite{rokicki2014qtm}, and the
$2\times2\times2$ cube was solved by breadth-first search over its Cayley graph \cite{cooperman1990}.
Breadth-first search of large implicit graphs is studied in \cite{korf2008,korfschultze2005,kunkle2009}.

For $n\times n\times n$ cubes the diameter grows as $\Theta(n^2/\log n)$ \cite{demaine2011algorithms}.
Given a scramble of an $n\times n\times n$ cube and an integer $k$, deciding whether the scramble
can be solved in at most $k$ moves is NP-complete \cite{demaine2018np}. For permutation groups given
by generators, deciding whether an element is a product of at most $k$ generators is NP-hard
\cite{evengoldreich1981}, and Jerrum's bounded-length generator-sequence decision problem is
PSPACE-complete \cite{jerrum1985}, while, for groups generated by cycles of bounded length, words of
polynomial length can be found in polynomial time \cite{driscollfurst1987}. The diameter of Cayley graphs of permutation groups is bounded by Babai and
Seress \cite{babaiseress1988,babaiseress1992} and, for the symmetric and alternating groups and hence
for transitive groups, quasi-polynomially in the degree by Helfgott and Seress
\cite{helfgottseress2014}.

Optimal solving of single positions uses admissible heuristics \cite{hart1968,pearl1984}, iterative
deepening \cite{korf1985}, pattern databases \cite{culberson1998,korf1997,felner2004} and the removal
of duplicate words \cite{taylorkorf1993}; learned search has also been applied to the cube
\cite{agostinelli2019}. Merino and Subercaseaux bound the cube's diameter by $36$ with high
confidence from random samples \cite{merino2024demigod}, Hirata estimates the diameters of cube
groups probabilistically \cite{hirata2024}, Salkinder gives counting bounds for large cubes
\cite{salkinder2021}, and Adams et al.\ survey God numbers of graphs, games and groups
\cite{adams2026}. With tips omitted, the Pyraminx and Jing's Pyraminx have diameters $11$ and $12$,
respectively \cite{jaap}.

For the Master Pyraminx, a 2019 online analysis by xyzzy \cite{xyzzy2019masterpyraminx} counted the core
positions, introduced the two phase-1 coordinates used here (the relative permutation of the wings,
and the comparison of the total corner twist with the image of the centre permutation in
$\Alt_4/V_4$), counted the cosets, and reported their depth distribution, including the unique
deepest coset. From the maximal depth $14$ and the diameter $12$ of the wide-turn puzzle
\cite{jaap} it obtained the bounds $14\le\GN\le26$ for the core, and it suggested adding $4$ for the
tips. In the same discussion, Whitmore \cite{whitmore2019masterpyraminx} reported core positions that need $20$
moves, found by solving one coset by computer, among them the superflip with one corner twisted, and
conjectured the core diameter to be $20$; the depth distribution of that coset was posted, but not the
search that produced it. \Cref{tab:previous} summarises these bounds together with
those proved here.

\begin{table}[!htb]
\centering\small
\begin{tabular}{@{}lll@{}}
\toprule
Core, outer-block turn metric & Bound & Source\\
\midrule
lower & $14$ (phase-1 depth) & \cite{xyzzy2019masterpyraminx}, 2019\\
lower & $20$ (computational, search not published) & \cite{whitmore2019masterpyraminx}, 2019\\
upper & $26=14+12$ (two-phase) & \cite{xyzzy2019masterpyraminx}, 2019; \cref{cor:first}\\
\midrule
lower & $20$, proved & this paper, \cref{thm:lb20}\\
upper & $20$ & this paper, \cref{thm:20}\\
\bottomrule
\end{tabular}
\caption{Bounds on God's number of the core. With the tips, add $4$ (Proposition~\ref{prop:tips}).}\label{tab:previous}
\end{table}

Relative to that analysis, the present paper contributes the following. We prove that the two
coordinates classify the right cosets of the wide-turn subgroup (\cref{thm:coset}) and recompute the
depth distribution by an exact computation (\cref{prop:p1}). We prove that the distance of a full
position is exactly the distance of its core plus the number of misaligned tips
(\cref{prop:tips}), so the tips add $4$ to the diameter and not merely at most $4$. We lower the
upper bound for the core from $26$ to $20$ by adapting the coset-covering and symmetry methods of
\cite{rokicki2013diameter}, and we prove the lower bound $20$ by an exhaustive search that excludes
every shorter solution of the twisted superflip. Together these turn the conjectured core diameter $20$ into a theorem and give
$\GN=24$ for the full puzzle.

\section{The Master Pyraminx}\label{sec:puzzle}

\subsection{Geometry and pieces}\label{sec:pieces}

\begin{figure}[!htb]
\centering
\begin{tikzpicture}[scale=0.92]
\filldraw[fill=black!12, draw=black!70] (1.725,2.988) -- (2.875,2.988) -- (2.300,3.984) -- cycle; \node[font=\scriptsize] at (2.300,3.320) {T};
\filldraw[fill=blue!18, draw=black!70] (1.150,1.992) -- (2.300,1.992) -- (1.725,2.988) -- cycle; \node[font=\scriptsize] at (1.725,2.324) {W};
\filldraw[fill=blue!18, draw=black!70] (2.300,1.992) -- (3.450,1.992) -- (2.875,2.988) -- cycle; \node[font=\scriptsize] at (2.875,2.324) {W};
\filldraw[fill=green!25, draw=black!70] (1.725,2.988) -- (2.875,2.988) -- (2.300,1.992) -- cycle; \node[font=\scriptsize] at (2.300,2.656) {C};
\filldraw[fill=blue!18, draw=black!70] (0.575,0.996) -- (1.725,0.996) -- (1.150,1.992) -- cycle; \node[font=\scriptsize] at (1.150,1.328) {W};
\filldraw[fill=orange!35, draw=black!70] (1.725,0.996) -- (2.875,0.996) -- (2.300,1.992) -- cycle; \node[font=\scriptsize] at (2.300,1.328) {Z};
\filldraw[fill=blue!18, draw=black!70] (2.875,0.996) -- (4.025,0.996) -- (3.450,1.992) -- cycle; \node[font=\scriptsize] at (3.450,1.328) {W};
\filldraw[fill=red!22, draw=black!70] (1.150,1.992) -- (2.300,1.992) -- (1.725,0.996) -- cycle; \node[font=\scriptsize] at (1.725,1.660) {M};
\filldraw[fill=red!22, draw=black!70] (2.300,1.992) -- (3.450,1.992) -- (2.875,0.996) -- cycle; \node[font=\scriptsize] at (2.875,1.660) {M};
\filldraw[fill=black!12, draw=black!70] (0.000,0.000) -- (1.150,0.000) -- (0.575,0.996) -- cycle; \node[font=\scriptsize] at (0.575,0.332) {T};
\filldraw[fill=blue!18, draw=black!70] (1.150,0.000) -- (2.300,0.000) -- (1.725,0.996) -- cycle; \node[font=\scriptsize] at (1.725,0.332) {W};
\filldraw[fill=blue!18, draw=black!70] (2.300,0.000) -- (3.450,0.000) -- (2.875,0.996) -- cycle; \node[font=\scriptsize] at (2.875,0.332) {W};
\filldraw[fill=black!12, draw=black!70] (3.450,0.000) -- (4.600,0.000) -- (4.025,0.996) -- cycle; \node[font=\scriptsize] at (4.025,0.332) {T};
\filldraw[fill=green!25, draw=black!70] (0.575,0.996) -- (1.725,0.996) -- (1.150,0.000) -- cycle; \node[font=\scriptsize] at (1.150,0.664) {C};
\filldraw[fill=red!22, draw=black!70] (1.725,0.996) -- (2.875,0.996) -- (2.300,0.000) -- cycle; \node[font=\scriptsize] at (2.300,0.664) {M};
\filldraw[fill=green!25, draw=black!70] (2.875,0.996) -- (4.025,0.996) -- (3.450,0.000) -- cycle; \node[font=\scriptsize] at (3.450,0.664) {C};
\draw[dashed, thick, blue!60!black] (-0.4,1.992) -- (5.0,1.992) node[right, font=\scriptsize]{$s_U$};
\draw[dashed, thick, red!60!black] (-0.4,0.996) -- (5.0,0.996) node[right, font=\scriptsize]{$d_U$};
\node[font=\small] at (2.3,4.25) {$U$};
\node[font=\small] at (-0.25,-0.2) {$L$}; \node[font=\small] at (4.85,-0.2) {$R$};
\node[font=\scriptsize, align=left, anchor=north west] at (-0.3,-0.45) {T tip, C corner, W wing, M midge, Z centre};
\begin{scope}[xshift=7.6cm]
\coordinate (X) at (0,4); \coordinate (A) at (-2.2,0); \coordinate (B) at (2.2,0);
\fill[black!12] (X) -- ($(X)!0.25!(A)$) -- ($(X)!0.25!(B)$) -- cycle;
\fill[green!20] ($(X)!0.25!(A)$) -- ($(X)!0.5!(A)$) -- ($(X)!0.5!(B)$) -- ($(X)!0.25!(B)$) -- cycle;
\fill[red!15] ($(X)!0.5!(A)$) -- ($(X)!0.75!(A)$) -- ($(X)!0.75!(B)$) -- ($(X)!0.5!(B)$) -- cycle;
\fill[blue!8] ($(X)!0.75!(A)$) -- (A) -- (B) -- ($(X)!0.75!(B)$) -- cycle;
\draw[thick] (X) -- (A) -- (B) -- cycle;
\foreach \f in {0.25,0.5,0.75} \draw[dashed] ($(X)!\f!(A)$) -- ($(X)!\f!(B)$);
\node[above] at (X) {$X$};
\node[font=\scriptsize, anchor=west] at (2.4,3.6) {tip ($1$ piece)};
\node[font=\scriptsize] at (0,2.5) {corner layer};
\node[font=\scriptsize] at (0,1.5) {next layer};
\node[font=\scriptsize] at (0,0.5) {base};
\draw[decorate,decoration={brace,amplitude=5pt}] (3.9,3.1) -- (3.9,2.02) node[midway,right=6pt,font=\scriptsize] {$4$ pieces};
\draw[decorate,decoration={brace,amplitude=5pt}] (3.9,1.98) -- (3.9,1.02) node[midway,right=6pt,font=\scriptsize] {$9$ pieces};
\draw[decorate,decoration={brace,amplitude=5pt}] (3.9,0.98) -- (3.9,0.0) node[midway,right=6pt,font=\scriptsize] {$16$ pieces};
\end{scope}
\end{tikzpicture}
\caption{Left: the face opposite $B$, with the type of the piece under each sticker. The dashed lines
are the cuts of the shallow turn $s_U$ and the wide turn $d_U$; each turns everything above its line.
Right: the four layers at a vertex $X$, seen from the side.}\label{fig:puzzle}
\end{figure}
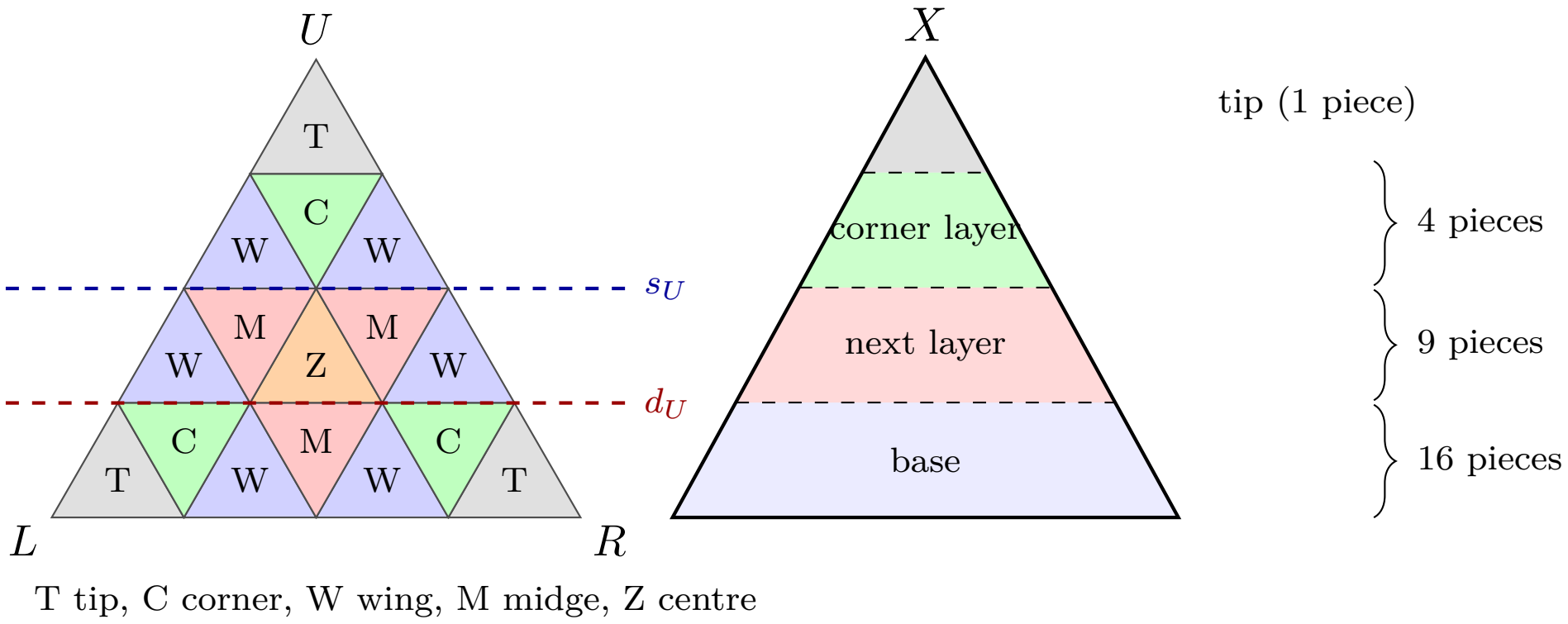

The Master Pyraminx is a regular tetrahedron. We name its vertices $U$, $L$, $R$ and $B$ (up,
left, right and back) and number them $0,1,2,3$ in this order, and we name each face by the vertex
opposite it. The solid is cut by twelve planes, three parallel to each face, at a quarter, a half
and three quarters of the distance from the face to the opposite vertex. On the surface these cuts
divide each face into $16$ small triangles, so the puzzle carries $4\cdot16=64$ stickers; in the
solved position each face has a single colour. The planes cut the puzzle into $30$ movable pieces,
of five kinds (\cref{fig:puzzle}, left).
\begin{itemize}[leftmargin=*]
\item The $4$ \emph{tips} sit at the vertices. A tip has three stickers, one on each face that meets
      at its vertex.
\item The $4$ \emph{corners} sit directly below the tips. A corner also has three stickers, one on
      each face at its vertex, each adjacent to the tip's sticker. Corner $i$ is the corner at vertex
      $i$.
\item The $6$ \emph{midges} sit at the midpoints of the six edges, one per edge, and have two
      stickers, one on each face that meets at the edge. We number the edges, and the places of the
      midges, $0,\dots,5$ in the order $UL,UR,UB,LR,LB,RB$.
\item The $12$ \emph{wings} sit two on each edge, one on either side of the midge, and have two
      stickers. On edge $j$ the wing place beside the first vertex of the edge is numbered $2j$ and
      the one beside the second vertex $2j+1$.
\item The $4$ \emph{centres} sit one in the middle of each face and have one sticker. The centre
      place $i$ is the face opposite vertex $i$.
\end{itemize}
Each face shows $3$ tips, $3$ corners, $6$ wings, $3$ midges and $1$ centre, which accounts for its
$16$ stickers. Each piece is numbered by the place it occupies in the solved position, its
\emph{home}.

Tips and corners never leave their vertex; each can sit there in three ways, so it has an
orientation in $\Z_3$, its \emph{twist}, which is $0$ at home. A midge can move to any edge and can
sit in it in two ways; its orientation in $\Z_2$ is its \emph{flip}. A wing moves among the twelve
wing places, but in a given place it can sit in only one way, so a wing has no orientation. A centre
moves among the four faces; it has a single sticker, so its rotation within the face is not visible
and only its place matters.

\subsection{Layers, moves and the metric}\label{sec:moves}

Fix a vertex $X$. Three of the twelve planes are perpendicular to the axis through $X$ and the centre
of the opposite face, and they divide the puzzle into four \emph{layers} (\cref{fig:puzzle},
right):
\begin{itemize}[leftmargin=*]
\item the \emph{tip} at $X$;
\item the \emph{corner layer}: the corner at $X$ and the three wings beside $X$;
\item the \emph{next layer}: the three midges and the three remaining wings of the three edges at
      $X$, and the centres of the three faces at $X$;
\item the \emph{base}: the $16$ pieces of the face opposite $X$.
\end{itemize}
These contain $1+4+9+16=30$ pieces. Each layer can be turned about the axis by a third of a full
turn in either direction. An \emph{outer block} at $X$ is a set of consecutive layers that contains
the tip and is not the whole puzzle, and a \emph{move} turns one outer block by $\pm120^\circ$. At
each vertex there are three outer blocks, which give the three kinds of move:
\begin{itemize}[leftmargin=*]
\item the \emph{tip turn} $t_X$ turns the tip alone; it twists the tip at $X$ and moves nothing
      else;
\item the \emph{shallow turn} $s_X$ turns the tip and the corner layer; it twists the tip and the
      corner at $X$ by one third and moves the three wings beside $X$ cyclically;
\item the \emph{wide turn} $d_X$ turns the tip, the corner layer and the next layer; besides the
      effect of $s_X$, it carries the three edges at $X$ cyclically onto one another, each as a rigid
      block of a wing, a midge and a wing, and moves the three centres at $X$ cyclically. In all it
      moves one corner, six wings, three midges and three centres.
\end{itemize}
With the inverses $t_X^{-1},s_X^{-1},d_X^{-1}$, which turn the same blocks the other way, there are
$4\cdot3\cdot2=24$ moves. We write $\St$ for this set. The \emph{outer-block turn metric} counts
each of them as one move, as the metric of the same name does for $n\times n\times n$ cubes, where
a turn of any block of layers that contains a face layer counts as one move.

Every move has order $3$, so $g^2=g^{-1}$, and moves at the same vertex commute, since they turn
nested blocks about the same axis. The length of a word in the moves is its number of letters; thus
$s_U\,d_U^{-1}\,t_U$ has length $3$ although all three turns are at $U$, and a shortest word never
contains the same letter twice in succession. We write $\langle\rangle$ for the empty word. Turning the base alone at $X$ equals $d_X^{-1}$ up to
a global reorientation of the puzzle; the coordinates of \cref{sec:group} record places in a fixed
frame of the vertices, so we use the outer blocks only. Turning an inner layer alone is a product
of two moves; for example $d_X\,s_X^{-1}$ turns the next layer alone. In the outer-block turn
metric an inner-layer turn therefore costs two moves, and this metric can differ from one that
counts every layer turn as a single move.

In the customary notation for these puzzles a capital letter is the shallow turn at that vertex, the
suffix $\mathrm w$ makes it wide, a lower-case letter is the tip turn, and a prime marks the inverse:
$\mathrm U=s_U$, $\mathrm{Uw}=d_U$, $\mathrm u=t_U$ and $\mathrm{Uw}'=d_U^{-1}$. We print explicit
solutions in both notations. Both directions at a vertex belong to the move set, so interchanging
their names leaves the metric unchanged. The following convention fixes the notation for the
printed words. With the place-to-piece convention of \eqref{eq:action} below, the positive wide
turns $d_U,d_L,d_R,d_B$ permute the centre places by the cycles
\[
(1\ 3\ 2),\qquad(0\ 2\ 3),\qquad(0\ 3\ 1),\qquad(0\ 1\ 2),
\]
respectively, and a positive turn, shallow or wide, adds $1$ to the twist of the corner at its
vertex. A reflection of the tetrahedron reverses the direction of every turn and permutes the
vertex labels by an odd permutation (\cref{prop:sym}).

\subsection{Positions and the group}\label{sec:group}

Removing the four tips leaves a puzzle that we call the \emph{core}; its moves are the $16$
shallow and wide turns $s_X^{\pm1},d_X^{\pm1}$, whose set we denote by $S$. We describe the core
first, and add the tips in \cref{sec:tips}. A position of the core records the twist of each corner
and, for each place, the piece that occupies it. It is a tuple
\[
s=(c,\mu,f,w,z)\in \Z_3^4\times S_6\times\Z_2^6\times S_{12}\times S_4 ,
\]
where $c_i$ is the twist of corner $i$, $\mu(j)$ is the midge in edge $j$ and $f_j$ its flip, $w(k)$
is the wing in wing place $k$, and $z(j)$ is the centre in centre place $j$. The solved position is
$e=(0,\id,0,\id,\id)$. A move $g$ is described by five tables: the twists $\gamma_g\in\Z_3^4$ it adds
to the corners, the permutations $\mu_g\in S_6$, $\omega_g\in S_{12}$ and $\zeta_g\in S_4$ it induces
on the midge, wing and centre places, and the flips $\varepsilon_g\in\Z_2^6$ it adds to the midges. It
acts on the right by
\begin{equation}\label{eq:action}
(c,\mu,f,w,z)\cdot g=\bigl(c+\gamma_g,\ \mu\circ\mu_g,\ f\circ\mu_g+\varepsilon_g,\ w\circ\omega_g,\ z\circ\zeta_g\bigr).
\end{equation}
With an arbitrary tuple in place of the tables of $g$, \eqref{eq:action} is the product of the group
$W=\Z_3^4\times(\Z_2\wr S_6)\times S_{12}\times S_4$ \cite{rotman1995,dixonmortimer1996}. The moves
generate a subgroup $G\le W$, the \emph{core group}; we identify a position with the element of $G$
that takes $e$ to it, so that $s\cdot g$ is the product $sg$, and a word acts letter by letter from
left to right. The move tables are generated from a piece-level geometric model of the
puzzle and checked against a second, sticker-level model (\cref{sec:verify}). For $s\in G$ let $d(s)$ be the least length of a word $w$ in $S$ with $s\cdot
w=e$, the \emph{distance} of $s$. Since $S=S^{-1}$, $d(s)=|s|_S$, and $\GN(G,S)=\max_{s\in G}d(s)$.

Not every tuple is a position. Each move is a product of $3$-cycles of places, so the moves preserve
the parity of the permutations, and, as we show next, the total flip of the midges. These are the
only restrictions.

\begin{proposition}\label{prop:structure}
Let $P\le W$ be the set of tuples whose midge, wing and centre permutations are even and whose midge
flips sum to $0$ mod $2$. Then $G=P$, so
\[
|G|=\underbrace{3^4}_{\text{corners}}\cdot\underbrace{2^5\cdot\tfrac{6!}{2}}_{\text{midges}}\cdot
\underbrace{\tfrac{12!}{2}}_{\text{wings}}\cdot\underbrace{\tfrac{4!}{2}}_{\text{centres}}
=81\cdot11{,}520\cdot239{,}500{,}800\cdot12=2{,}681{,}795{,}837{,}952{,}000,
\]
and $G\cong\Z_3^4\times(\Z_2^5\rtimes\Alt_6)\times\Alt_{12}\times\Alt_4$.
\end{proposition}
\begin{proof}
$P$ is a subgroup of $W$: parity of permutations is multiplicative, and by \eqref{eq:action} the
flip sum of a product is the sum of the flip sums, since $\mu_g$ only reorders the flips.

We show $G\le P$. It suffices that every move $g$ lies in $P$. Since $g^3=e$, each of
$\mu_g,\omega_g,\zeta_g$ has order dividing $3$, hence is a product of disjoint $3$-cycles, which is
even. Applying \eqref{eq:action} three times, a midge in an edge fixed by $\mu_g$ returns with flip
$3\varepsilon_g(j)=\varepsilon_g(j)$, and a midge on a $3$-cycle $(j_1\,j_2\,j_3)$ of $\mu_g$ returns
with flip $\varepsilon_g(j_1)+\varepsilon_g(j_2)+\varepsilon_g(j_3)$. As $g^3=e$ both are $0$, so the
flips of $g$ sum to $0$ on every cycle and hence in total.

$P$ is the direct product of its four parts. The corners contribute all $3^4=81$ twist vectors. The
midges contribute the pairs $(\mu,f)$ with $\mu\in\Alt_6$, of which there are $6!/2=360$, and $f$ of
even sum, of which there are $2^5=32$, since $f_0,\dots,f_4$ are free and determine $f_5$; these
$11{,}520$ pairs form the subgroup $\Z_2^5\rtimes\Alt_6$ of $\Z_2\wr S_6$. The wings contribute
$\Alt_{12}$, of order $12!/2=239{,}500{,}800$, and the centres $\Alt_4$, of order $12$.

Finally $|G|\le|P|$, and the Schreier--Sims algorithm \cite{sims1970,seress2003,holt2005,butler1991},
run in two independently built models of the puzzle, gives $|G|=|P|$ (computation (C1)). Hence
$G=P$.
\end{proof}

\section{The tips}\label{sec:tips}

Let $\rho_X\in\Z_3$ be the twist of the tip at $X$. A position of the full puzzle is a pair
$(s,\rho)\in G\times\Z_3^4$. The moves $s_X^{\pm1}$ and $d_X^{\pm1}$ twist the tip and the corner at
$X$ both by $\pm1$; $t_X^{\pm1}$ twists the tip by $\pm1$ and nothing else; moves at other vertices
twist neither. So a move $g\in S$ at $X$ multiplies a position by $(g,\pm\mathbf e_X)$, and a tip
turn by $(e,\pm\mathbf e_X)$, where $\mathbf e_X$ is the unit vector at $X$. The group $\Gt\le
G\times\Z_3^4$ generated by these $24$ elements is the set of positions reachable from $(e,0)$. We
write $\tilde d(x)$ for the least length of a word in $\St$ that solves $x$. The \emph{tip offset}
of $(s,\rho)$ is $\theta=\rho-c\in\Z_3^4$, the twist of each tip relative to its corner, and
$|\theta|$ is the number of its nonzero coordinates.

\begin{proposition}\label{prop:tips}
$\Gt=G\times\Z_3^4$, so $|\Gt|=81\,|G|=217{,}225{,}462{,}874{,}112{,}000$. If $(s,\rho)$ has tip
offset $\theta$, then $\tilde d(s,\rho)=d(s)+|\theta|$. Hence $\GN(\Gt,\St)=\GN(G,S)+4$.
\end{proposition}
\begin{proof}
The corner twist is a factor of the direct product $W$, so $s\mapsto c$ is a homomorphism
$G\to\Z_3^4$ and $\Psi:(s,\rho)\mapsto(s,\rho-c)$ is an automorphism of $G\times\Z_3^4$. A move
$g\in S$ at $X$ changes $\rho_X$ and $c_X$ by the same amount, so $\Psi$ maps its generator to
$(g,0)$, and it fixes the generator $(e,\pm\mathbf e_X)$ of $t_X^{\pm1}$. The elements $(g,0)$
generate $G\times\{0\}$ and the elements $(e,\pm\mathbf e_X)$ generate $\{e\}\times\Z_3^4$, so
$\Psi(\Gt)=G\times\Z_3^4$ and hence $\Gt=G\times\Z_3^4$. In the coordinates $(s,\theta)$ a move of
$S$ acts on $s$ by \eqref{eq:action} and fixes $\theta$, and $t_X^{\pm1}$ fixes $s$ and adds $\pm1$
to $\theta_X$.

Let $w$ be a word in $\St$ that solves $(s,\rho)$. Deleting its tip turns leaves a word in $S$ that
solves $s$, of length at least $d(s)$. For each $X$ with $\theta_X\ne0$ the exponents of $t_X$ in
$w$ sum to $-\theta_X\ne0$, so $w$ contains a letter $t_X^{\pm1}$. Hence $|w|\ge d(s)+|\theta|$.
Conversely, a shortest word for $s$ followed by the single letter $t_X^{-\theta_X}$ for each $X$
with $\theta_X\ne0$ solves $(s,\rho)$ and has length $d(s)+|\theta|$. The maximum of $d(s)+|\theta|$
is attained with $d(s)=\GN(G,S)$ and all four $\theta_X\ne0$.
\end{proof}

It remains to prove $\GN(G,S)=20$. From here on $\GN$ and $d$ refer to the core.

\section{The subgroup \texorpdfstring{$H$}{H} and its cosets}\label{sec:coset}\label{sec:H}

Let $H=\langle d_U,d_L,d_R,d_B\rangle$ be the subgroup generated by the eight wide turns, and let
$\dH$ be the distance in $H$ with respect to them. A wide turn carries each edge as a rigid block, so
in an element of $H$ every wing sits beside its own midge, on the correct side, and on the remaining
pieces $H$ acts as Jing's Pyraminx \cite{jaap}. A position in $H$ is therefore determined by its
corners, midges and centres. If the puzzle could be taken apart and reassembled with the edges kept
rigid, these could be arranged in $3^4\cdot6!\cdot2^6\cdot4!$ ways; the moves allow only even
permutations, an even total flip, and, as we show in \cref{lem:H}, one further condition linking the
corner twists to the centres, which leaves $27$ of the $81$ twist vectors for each arrangement of the
centres. This gives $11{,}520\cdot12\cdot27=3{,}732{,}480$, and a breadth-first search confirms that
all of these are reached.

\begin{proposition}\label{prop:Hdiam}
$|H|=3{,}732{,}480$, and $H$ has diameter $12$ with respect to the wide turns; the numbers of
elements at each distance are given in \cref{tab:H}.
\end{proposition}
\begin{proof}[Computation (C3)]
Breadth-first search from $e$ under the eight wide turns \cite{korf2008,cooperman1990}, in the
piece-level model by two programs that share no code; the profile carries over to the sticker-level
model by the isomorphism of \cref{sec:verify}, which maps wide turns to wide turns. The profile agrees with the one published for Jing's Pyraminx \cite{jaap}. The
entries for distances $0$ and $1$ are clear, since the eight wide turns are distinct and none is
$e$.
\end{proof}

\begin{table}[!htb]
\centering\small
\setlength{\tabcolsep}{4pt}
\begin{tabular}{@{}lrrrrrrrrrrrrr@{}}
\toprule
$k$ & 0 & 1 & 2 & 3 & 4 & 5 & 6 & 7 & 8 & 9 & 10 & 11 & 12\\
\midrule
$\dH=k$ & 1 & 8 & 48 & 288 & 1{,}728 & 10{,}128 & 57{,}780 & 305{,}483 & 1{,}239{,}266 & 1{,}879{,}631 & 237{,}320 & 778 & 21\\
\bottomrule
\end{tabular}
\caption{The number of elements of $H$ at each distance $k$ from $e$ under the wide turns. The
entries sum to $3{,}732{,}480$.}\label{tab:H}
\end{table}

\begin{corollary}\label{cor:index}
$H$ has $718{,}502{,}400$ right cosets in $G$.
\end{corollary}
\begin{proof}
By \cref{prop:structure,prop:Hdiam},
\[
[G:H]=\frac{|G|}{|H|}=\frac{3^4\cdot11{,}520\cdot\frac{12!}{2}\cdot12}{11{,}520\cdot12\cdot27}
=3\cdot\frac{12!}{2}=3\cdot239{,}500{,}800=718{,}502{,}400. \qedhere
\]
\end{proof}

Each coset has $3{,}732{,}480$ positions. To handle the cosets without listing their positions, we
attach to each position an invariant $\kappa=(u,\delta)$ that depends only on its coset and
determines it. The count above already suggests its form: a coset is described by an even
permutation of the $12$ wings, which records where the wings are relative to the midges, together
with one value in $\Z_3$, which records the corner condition.

\subsection{The invariant}

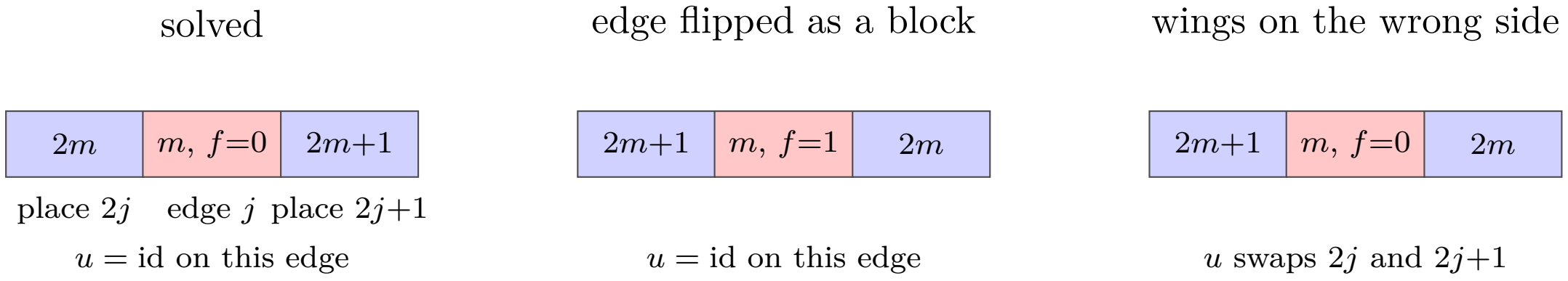
\begin{figure}[!htb]
\centering
\begin{tikzpicture}[x=1cm,y=1cm, every node/.style={font=\scriptsize}]
\tikzset{wg/.style={draw=black!70, fill=blue!18, minimum width=1.25cm, minimum height=0.6cm},
  md/.style={draw=black!70, fill=red!22, minimum width=1.25cm, minimum height=0.6cm}}
\node at (1.25,1.1) {\small solved};
\node[wg] at (0,0) {$2m$}; \node[md] at (1.25,0) {$m$, $f{=}0$}; \node[wg] at (2.5,0) {$2m{+}1$};
\node at (0,-0.6) {place $2j$}; \node at (1.25,-0.6) {edge $j$}; \node at (2.5,-0.6) {place $2j{+}1$};
\node at (1.25,-1.05) {$u=\id$ on this edge};
\begin{scope}[xshift=5.2cm]
\node at (1.25,1.1) {\small edge flipped as a block};
\node[wg] at (0,0) {$2m{+}1$}; \node[md] at (1.25,0) {$m$, $f{=}1$}; \node[wg] at (2.5,0) {$2m$};
\node at (1.25,-1.05) {$u=\id$ on this edge};
\end{scope}
\begin{scope}[xshift=10.4cm]
\node at (1.25,1.1) {\small wings on the wrong side};
\node[wg] at (0,0) {$2m{+}1$}; \node[md] at (1.25,0) {$m$, $f{=}0$}; \node[wg] at (2.5,0) {$2m$};
\node at (1.25,-1.05) {$u$ swaps $2j$ and $2j{+}1$};
\end{scope}
\end{tikzpicture}
\caption{The frame of an edge. Wings are read relative to the midge beside them, so an edge flipped
as a rigid block (middle), as a wide turn may do, still has $u=\id$. Each edge of the twisted
superflip $\SF^{+}$ (midge flipped, wings at home) is the right-hand edge flipped as a block, so $u$
swaps $2j$ and $2j{+}1$ on every edge.}\label{fig:frame}
\end{figure}

Edge $j$ owns the ordered pair of wing places $(2j,2j+1)$, and midge $m$ owns the ordered pair of
wings $(2m,2m+1)$. The \emph{frame} of a position $s=(c,\mu,f,w,z)$ is the permutation
$\mathrm{Fr}_s\in S_{12}$ with
\[
\mathrm{Fr}_s(2j+i)=2\mu(j)+(i\oplus f_j)\qquad(0\le j<6,\ i\in\{0,1\}),
\]
the wing that belongs in wing place $2j+i$ given the midge in edge $j$ and its flip
(\cref{fig:frame}). Reading each wing relative to the frame gives
\[
u(s)=\mathrm{Fr}_s^{-1}\circ w\in S_{12};
\]
$u(s)=\id$ means that every wing sits beside its own midge, on the correct side. For the second
component, note that the forward wide turns permute the centres as the rotations by $+120^\circ$
about the four vertices. These form one conjugacy class of the rotation group $\Alt_4$, and
$\Alt_4/V_4\cong\Z_3$ \cite{rotman1995}, so there is a unique homomorphism $\varphi:\Alt_4\to\Z_3$
that is $+1$ on all four. Since $z\in\Alt_4$ for $s\in G$, we may put
\[
\delta(s)=c_0+c_1+c_2+c_3-\varphi(z)\bmod3,\qquad \kappa(s)=(u(s),\delta(s)).
\]
For example, let the \emph{twisted superflip} $\SF^{+}$ be the position in which every midge is in
its own edge but flipped, every corner is twisted once in the same direction, $c=(1,1,1,1)$, and
every other piece is at home. Every frame is reversed while every wing is at home, so
$u(\SF^{+})=\prod_j(2j\ \,2j{+}1)$, and $\delta(\SF^{+})=4\equiv1$.

\begin{proposition}\label{prop:action}
For a move $g$ let $\beta_g\in S_{12}$ be $\beta_g(2j+i)=2\mu_g(j)+(i\oplus\varepsilon_g(j))$ and
$\Delta_g=\sum_i\gamma_g(i)-\varphi(\zeta_g)$. Then for every $s\in G$
\[
u(s\cdot g)=\beta_g^{-1}\circ u(s)\circ\omega_g,\qquad \delta(s\cdot g)=\delta(s)+\Delta_g .
\]
\end{proposition}
\begin{proof}
By \eqref{eq:action}, $s\cdot g$ has midges $\mu\circ\mu_g$ and flips $f\circ\mu_g+\varepsilon_g$, so
\[
\mathrm{Fr}_{s\cdot g}(2j+i)=2\mu(\mu_g(j))+\bigl(i\oplus\varepsilon_g(j)\oplus f_{\mu_g(j)}\bigr)
=\mathrm{Fr}_s\bigl(\beta_g(2j+i)\bigr).
\]
Thus $\mathrm{Fr}_{s\cdot g}=\mathrm{Fr}_s\circ\beta_g$, and with wings $w\circ\omega_g$ we get
$u(s\cdot g)=\beta_g^{-1}\circ\mathrm{Fr}_s^{-1}\circ w\circ\omega_g$. For $\delta$, the twists become
$c+\gamma_g$ and $\varphi(z\circ\zeta_g)=\varphi(z)+\varphi(\zeta_g)$.
\end{proof}

The move tables have two properties, which follow from the description of the moves in
\cref{sec:moves} and are read off the tables; their consequences, $\kappa=(\id,0)$ on all of $H$ and
\cref{prop:action} on $20{,}000$ random positions, are checked by program (computation (C2)):
\begin{itemize}[nosep,leftmargin=*]
\item[(W)] A wide turn $g$ carries each edge rigidly, so $\omega_g=\beta_g$; it twists only its own
      corner, by $+1$ if forward and $-1$ if backward, so $\sum_i\gamma_g(i)=\varphi(\zeta_g)$ and
      $\Delta_g=0$.
\item[(S)] A shallow turn $s_X^{\pm1}$ moves no midge and no centre, so $\beta_g=\id$ and
      $\varphi(\zeta_g)=0$; it cycles the three wings beside $X$ by a $3$-cycle,
      $\omega_g=\lambda_X^{\pm1}$, and twists the corner at $X$ by $\pm1$, so $\Delta_g=\pm1$.
\end{itemize}
So a wide turn acts by $u\mapsto\beta_g^{-1}u\beta_g$ and fixes $\delta$, and a shallow turn acts
by $u\mapsto u\lambda_X^{\pm1}$ and changes $\delta$ by $\pm1$. Both preserve the parity of $u$, and
$u(e)=\id$, so $u(s)\in\Alt_{12}$ for every $s\in G$.

\begin{lemma}\label{lem:H}
A position $s\in G$ lies in $H$ if and only if $\kappa(s)=(\id,0)$. At most
$11{,}520\cdot12\cdot27=3{,}732{,}480$ positions have this invariant.
\end{lemma}
\begin{proof}
If $s\in H$, write $s$ as a word in wide turns; starting from $\kappa(e)=(\id,0)$, each letter
conjugates $\id$ to $\id$ and fixes $\delta$ by (W), so $\kappa(s)=(\id,0)$.

Conversely let $H'=\{x\in G:\kappa(x)=(\id,0)\}\supseteq H$. For $x\in H'$ we have $w=\mathrm{Fr}_x$,
so $x$ is determined by $(c,\mu,f,z)$. By \cref{prop:structure}, $(\mu,f)$ takes at most $11{,}520$
values and $z\in\Alt_4$ at most $12$; given $z$, the condition $\delta=0$ fixes $c_0+c_1+c_2+c_3$
mod $3$, which leaves $27$ of the $81$ twist vectors. Hence $|H'|\le3{,}732{,}480=|H|$ by
\cref{prop:Hdiam}, and $H'=H$.
\end{proof}

\begin{theorem}\label{thm:coset}
For $s,s'\in G$, $\kappa(s)=\kappa(s')$ if and only if $Hs=Hs'$. The map $Hs\mapsto\kappa(s)$ is a
bijection from the right cosets of $H$ onto $\Alt_{12}\times\Z_3$.
\end{theorem}
\begin{proof}
By \cref{prop:action}, $\kappa(x\cdot g)$ depends only on $\kappa(x)$ and $g$; write
$\kappa(x)\cdot g$ for it and extend to words, so that $\kappa(x\cdot v)=\kappa(x)\cdot v$.

If $s'=hs$ with $h\in H$, let $v$ be a word for $s$. Then $s=e\cdot v$ and $s'=h\cdot v$, so
$\kappa(s')=\kappa(h)\cdot v=(\id,0)\cdot v=\kappa(s)$ by \cref{lem:H}. Conversely, if
$\kappa(s)=\kappa(s')$, let $v$ be a word for $s^{-1}$; then
$\kappa(s'\cdot v)=\kappa(s)\cdot v=\kappa(e)=(\id,0)$, so $s's^{-1}\in H$ by \cref{lem:H}.

So the map is well defined and injective, with image in $\Alt_{12}\times\Z_3$. That set has
$\frac{12!}{2}\cdot3=718{,}502{,}400$ elements, the number of cosets by \cref{cor:index}, so the map
is a bijection.
\end{proof}

\section{Phase-1 depths and the two-phase bound}\label{sec:depth}

A \emph{phase-1 path} for $s$ is a word $v$ with $s\cdot v\in H$, and the \emph{phase-1 depth}
$a(s)$ is the least length of such a word. If $s'=hs$ with $h\in H$, then $s'\cdot v\in H$ exactly
when $s\cdot v\in H$; so all positions of a coset have the same phase-1 paths and the same depth,
which we call the depth of the coset. By \cref{lem:H,thm:coset}, $s\cdot v\in H$ exactly when
$\kappa(s)\cdot v=(\id,0)$, so $a(s)$ is the distance from $\kappa(s)$ to $(\id,0)$ in the graph on
$\Alt_{12}\times\Z_3$ with an edge from $x$ to $x\cdot g$ for every move $g$. This is the Schreier
coset graph of $H$ \cite{schreier1927}; it is undirected because $x\cdot g\cdot g^{-1}=x$.

The first two depths can be found by hand.

\begin{lemma}\label{lem:depth1}
Exactly one coset has depth $0$, namely $H$, and exactly $8$ cosets have depth $1$, namely
$Hs_X^{\pm1}$ for the four vertices $X$.
\end{lemma}
\begin{proof}
Depth $0$ means $s\in H$. A coset $Hs\ne H$ has depth $1$ if and only if $s\cdot g\in H$ for some
move $g$, that is $Hs=Hg^{-1}$; since wide turns lie in $H$, $g^{-1}$ is a shallow turn. By (S),
$\kappa(s_X^{\pm1})=(\lambda_X^{\pm1},\pm1)$. The four $3$-cycles $\lambda_X$ move disjoint sets of
wings, because each wing place lies beside exactly one vertex, and $\lambda_X\ne\lambda_X^{-1}$; so
the $8$ invariants are distinct and none is $(\id,0)$. By \cref{thm:coset} the $8$ cosets are
distinct.
\end{proof}

For the remaining depths we search the coset graph breadth first. A position is stored as $32$ bytes
$b_0,\dots,b_{31}$ in the order $c,\mu,f,w,z$, that is $4+6+6+12+4$. \Algref{alg:coord} computes the
invariant from these bytes and applies \cref{prop:action} to it. A coset is indexed by
$3\,\mathrm{rank}(u)+\delta$, where $\mathrm{rank}:\Alt_{12}\to[0,12!/2)$ is the Lehmer code
\cite{lehmer1960,myrvoldruskey2001} of the first ten entries of $u$; the last two entries follow from
the parity. A table $D$ holds four bits for each of the $718{,}502{,}400$ indices. Starting with
$D=0$ at the index of $(\id,0)$ and $15$ (unseen) elsewhere, \Algref{alg:p1} fills level $a+1$ from
level $a$. While at most half of the indices have been seen it expands forward from the cosets at
level $a$; afterwards it scans the unseen cosets and looks for a neighbour at level $a$, which is
cheaper when few remain. Entries are four-bit fields packed two to a byte, so \textsc{CAS} denotes an
atomic compare-and-swap of the whole byte that changes one field and preserves the adjacent one; each
worker counts its successful updates, and the counts are summed after the level is complete. The
search ends at the first level that adds no index, and stops with an error unless all $N$ indices
have been seen; as \cref{prop:p1} records, all are seen after level $14$, so the value $15$, which
marks an unseen index, is never assigned as a depth. For a position $x$ we write $D(x)$ for the entry of $D$ at the index of its
coset.

\begin{algorithm}[!htb]
\caption{The invariant, its move action, and its rank}\label{alg:coord}
\begin{algorithmic}[1]
\Require a position as its bytes $b_0,\dots,b_{31}$ (\textsc{Coord}); a relative wing permutation $u\in\Alt_{12}$ and a move $g$ (\textsc{MoveCoord}); $u\in\Alt_{12}$ (\textsc{RankEven12});
\Ensure the invariant $(u,\delta)$ of the position; the first component of the invariant of the position after $g$; the rank of $u$ in $[0,12!/2)$;
\Function{Coord}{$b$} \Comment{state $\to(u,\delta)$}
  \For{$j=0..5$, $i=0,1$} $\ \mathit{finv}\bigl[2b_{4+j}+(i\oplus b_{10+j})\bigr]\gets 2j+i$ \EndFor
  \For{$k=0..11$} $\ u[k]\gets\mathit{finv}[b_{16+k}]$ \EndFor \Comment{wings read in the frames}
  \State $\delta\gets\bigl(b_0+b_1+b_2+b_3-\varphi(b_{28..31})\bigr)\bmod 3$
  \State \Return $(u,\delta)$
\EndFunction
\Function{MoveCoord}{$u,g$} \Comment{$u\mapsto\beta_g^{-1}\circ u\circ\omega_g$; $\delta$ becomes $\delta+\Delta_g$}
  \For{$k=0..11$} $\ u'[k]\gets\beta_g^{-1}\bigl[u[\omega_g[k]]\bigr]$ \EndFor
  \State \Return $u'$
\EndFunction
\Function{RankEven12}{$u$} \Comment{bijection $\Alt_{12}\to[0,12!/2)$}
  \State $r\gets0$; $\mathit{used}\gets\emptyset$
  \For{$i=0..9$} $\ \ell\gets u[i]-|\{v\in\mathit{used}:v<u[i]\}|$;\ $r\gets r\cdot(12-i)+\ell$;\ $\mathit{used}\gets\mathit{used}\cup\{u[i]\}$ \EndFor
  \State \Return $r$ \Comment{entries $10,11$ follow from parity}
\EndFunction
\Analysis{with $n=12$ wing places, \textsc{Coord} and \textsc{MoveCoord} take time $O(n)$ and
\textsc{RankEven12} time $O(n^2)$, from counting the smaller used entries; all three use space $O(n)$.}
\end{algorithmic}
\end{algorithm}

\begin{algorithm}[!htb]
\caption{The table $D$ of the depths of all cosets of $H$}\label{alg:p1}
\begin{algorithmic}[1]
\Require the move action on invariants (\Algref{alg:coord}) and the twist changes $\Delta_g$ of the $16$ moves;
\Ensure the table $D$ of four-bit entries, with $D[3\,\mathrm{rank}(u)+\delta]$ the depth of the coset with invariant $(u,\delta)$; or an error if some coset is never reached;
\State $N\gets3\cdot12!/2$; $D[\cdot]\gets15$; $D[3\cdot\mathrm{rank}(\id)+0]\gets0$; $\mathit{seen}\gets1$
\For{$a=0,1,2,\dots$}
  \State $\mathit{back}\gets(N-\mathit{seen}<\mathit{seen})$; $n\gets0$
  \ForAll{$r\in[0,12!/2)$ \textbf{in parallel chunks}} \Comment{one $u$, three values of $\delta$}
    \State $u\gets\textsc{UnrankEven12}(r)$ \Comment{the inverse of \textsc{RankEven12}}
    \ForAll{moves $g$}
      \State $u'\gets\textsc{MoveCoord}(u,g)$; $r'\gets\textsc{RankEven12}(u')$
      \For{$\delta=0,1,2$} $\ x\gets3r+\delta$;\ $y\gets3r'+(\delta+\Delta_g\bmod3)$
        \If{\textbf{not} \textit{back} \textbf{and} $D[x]=a$ \textbf{and} \textsc{CAS}$(D[y],15\to a+1)$} $n\gets n+1$ \EndIf
        \If{\textit{back} \textbf{and} $D[x]=15$ \textbf{and} $D[y]=a$ \textbf{and} \textsc{CAS}$(D[x],15\to a+1)$} $n\gets n+1$ \EndIf
      \EndFor
    \EndFor
  \EndFor
  \State $\mathit{seen}\gets\mathit{seen}+n$ \Comment{$n$ summed over all workers}
  \If{$n=0$} \Break \EndIf
\EndFor
\If{$\mathit{seen}<N$} \textbf{stop with an error} \EndIf
\Analysis{each level is one pass over the $12!/2$ values of $r$, with $|S|=16$ moves, one \textsc{MoveCoord} and
one \textsc{RankEven12} per move, and three values of $\delta$. Let $m=12!/2$ be the number of
values of $r$ and $\ell$ the number of passes; with the maximal depth $a_{\max}=14$ of
\cref{prop:p1}, $\ell=a_{\max}+2=16$. The time is therefore $O(\ell\,|S|\,m\,n^2)$, shared among the
workers. The space is $4N$ bits for $D$, and $O(n)$ for each worker.}
\end{algorithmic}
\end{algorithm}

\begin{proposition}\label{prop:p1}
The numbers of cosets of $H$ at depth $0,1,\dots,14$ are
$1$, $8$, $72$, $744$, $6{,}576$, $59{,}210$, $479{,}280$, $3{,}579{,}324$, $22{,}094{,}560$,
$105{,}140{,}230$, $291{,}360{,}283$, $268{,}127{,}727$, $27{,}628{,}904$, $25{,}480$ and $1$. No coset
has depth greater than $14$, and the single coset $\tau$ of depth $14$ has $u=\prod_j(2j\ \,2j{+}1)$
and $\delta=0$; the two cosets with the same $u$ and $\delta=1,2$ have depth $13$.
\end{proposition}
\begin{proof}[Computation (C4)]
The level after $14$ adds no index, and by then all $N$ indices have been seen. By \cref{thm:coset}
the level of an index is the depth of its coset. The first two counts agree with \cref{lem:depth1},
and the fifteen counts sum to $718{,}502{,}400$, so every coset is reached.
\end{proof}

Following a shortest phase-1 path $p$ for $s$ by a shortest wide-turn word for $s\cdot p$ solves
$s$. This is the bound of Kociemba's two-phase algorithm \cite{kociemba1992,kociembaweb}:
\begin{equation}\label{eq:twophase}
d(s)\le a(s)+\dH(s\cdot p)\le a(s)+12 .
\end{equation}

\begin{corollary}\label{cor:first}
$14\le\GN(G,S)\le26$. The $26{,}219{,}775$ cosets of depth at most $8$ satisfy $d\le20$, and the
remaining $692{,}282{,}625$ cosets have depth at least $9$.
\end{corollary}
\begin{proof}
Every word that solves $s$ ends at $e\in H$ and so is a phase-1 path; hence $d(s)\ge a(s)$, and a
position of $\tau$ has $d\ge14$. By \cref{prop:p1} every coset has $a\le14$, and by
\cref{prop:Hdiam} $\dH\le12$, so \eqref{eq:twophase} gives $d\le26$. A coset of depth $a\le8$ has
$d\le a+12\le20$; there are $1+8+72+744+6{,}576+59{,}210+479{,}280+3{,}579{,}324+22{,}094{,}560
=26{,}219{,}775$ of them, and $718{,}502{,}400-26{,}219{,}775=692{,}282{,}625$ remain.
\end{proof}

\section{The coset solver}\label{sec:cover}

The bound \eqref{eq:twophase} uses a single phase-1 path. Following Rokicki, Kociemba, Davidson and
Dethridge \cite{rokicki2013diameter}, we use many phase-1 paths for a coset at once. For cosets of depth at least $12$ one breadth-first
search in $H$ bounds all positions together; for depths $9$ to $11$ the bound is evaluated separately
for each of the few positions not already bounded by \eqref{eq:twophase}.

\subsection{Remainders and the covering lemma}

Fix a coset $C=Hx_C$ of depth $a$ and a shortest phase-1 path $p_0$ for $x_C$, the \emph{reference
path}. The \emph{remainder} of $s\in C$ is $t=s\cdot p_0$. Since $x_C\cdot p_0\in H$, right
multiplication by $p_0$ maps $C$ onto $H$, so $s\mapsto t$ is a bijection $C\to H$. By
\eqref{eq:twophase}, $d(s)\le a+\dH(t)$, so only a remainder with $\dH(t)>20-a$ can belong to a
position with $d>20$; we call such remainders \emph{dangerous}. Their number depends only on $a$ and
is read from \cref{tab:H}: for $a=9,10,\dots,14$ it is $21$, $799$, $238{,}119$, $2{,}117{,}750$,
$3{,}357{,}016$ and $3{,}662{,}499$. For a dangerous remainder we use other phase-1 paths.

\begin{lemma}[Covering]\label{lem:cover}
Let $p$ be any phase-1 path for $C$, of length $\ell_p$, and $k_p=p_0^{-1}p$. Then $k_p\in H$, and
every $s\in C$ with remainder $t$ satisfies $d(s)\le\ell_p+\dH(t\,k_p)$.
\end{lemma}
\begin{proof}
Here $p_0$ and $p$ also denote the elements they spell, so $k_p$ does not depend on $s$. For $s\in C$
with remainder $t=s\,p_0$ we have $s\,p=s\,p_0\,p_0^{-1}p=t\,k_p$. Both $t$ and $s\,p$ lie in $H$,
hence $k_p=t^{-1}(s\,p)\in H$. If $v$ is a shortest wide-turn word with $(t\,k_p)\cdot v=e$, then
$s\cdot p\,v=e$, and $p\,v$ has length $\ell_p+\dH(t\,k_p)$.
\end{proof}

For a finite set $\mathcal P$ of phase-1 paths for $C$, the \emph{covering
function} is
\[
F_{\mathcal P}(t)=\min_{p\in\mathcal P}\bigl(\ell_p+\dH(t\,k_p)\bigr)\qquad(t\in H).
\]
By \cref{lem:cover}, $d(s)\le F_{\mathcal P}(t)$ for every $s\in C$ with remainder $t$, whatever
$\mathcal P$ is, and $F_{\mathcal P}(t)\le a+\dH(t)$ whenever $p_0\in\mathcal P$, since
$k_{p_0}=\id$; the run does not rely on this inequality, because it takes the dangerous remainders
from $\dH$ directly. So the choice of
$\mathcal P$ affects only how many positions are left over, never the correctness of a bound. The
next lemma computes $F_{\mathcal P}$ on all of $H$ by one breadth-first search with several sources,
each entering at the level of its path.

\begin{lemma}\label{lem:layers}
For $L\ge a-1$ let $\Lambda_L=\{t\in H:F_{\mathcal P}(t)\le L\}$ and
$\Sigma_L=\{k_p^{-1}:p\in\mathcal P,\ \ell_p=L\}$. Then $\Lambda_{a-1}=\emptyset$ and, for $L\ge a$,
\[
\Lambda_L=\Sigma_L\ \cup\ \Lambda_{L-1}\ \cup\ \textstyle\bigcup_{g\text{ wide}}g\,\Lambda_{L-1}.
\]
\end{lemma}
\begin{proof}
For $k\in H$, $\dH(t\,k)$ is the distance from $k^{-1}$ to $t$ in the graph on $H$ with an edge from
$y$ to $g\,y$ for every wide turn $g$, since $t\,k=g_n\cdots g_1$ if and only if
$t=g_n\cdots g_1k^{-1}$. Every phase-1 path has length at least $a$, so $\Lambda_{a-1}=\emptyset$.
Let $t\in\Lambda_L$, attained by $p$. If $\ell_p=L$ then $t=k_p^{-1}\in\Sigma_L$. If
$\ell_p+\dH(t\,k_p)\le L-1$ then $t\in\Lambda_{L-1}$. If $\ell_p+\dH(t\,k_p)=L$ with $\ell_p<L$, the
last edge of a shortest path from $k_p^{-1}$ to $t$ is $y\mapsto g\,y=t$ with
$\ell_p+\dH(y\,k_p)=L-1$, so $t\in g\Lambda_{L-1}$. Conversely, $F_{\mathcal P}(k_p^{-1})\le\ell_p$;
$\Lambda_{L-1}\subseteq\Lambda_L$; and $\dH(g\,y\,k)\le\dH(y\,k)+1$ gives
$F_{\mathcal P}(g\,y)\le F_{\mathcal P}(y)+1$.
\end{proof}

\subsection{Collecting paths and computing the layers}

Phase-1 paths are collected by a depth-first search, \Algref{alg:collect}, which uses the
depth table $D$ to prune and stops a path when it first enters $H$. We collect paths of lengths $a$
to $a+2$. With the flag \textit{noEndWide} the search skips paths whose last move is a wide turn,
since such a path enters $H$ one move earlier; with the flag \textit{keepAll} it also keeps a path whose
endpoint in $H$ is that of an earlier path; this saves the duplicate test and, in the absence of a
cap, leaves every layer $\Lambda_L$ of \cref{lem:layers} the same as with one path per endpoint: the
later path has the same $k_p$ and a length at least as large, so its source already lies in
$\Lambda_{\ell_p}$. Under a cap, duplicates can only displace other paths,
which weakens the cover but never a bound. Without \textit{keepAll} it keeps only
one path per endpoint. When the automaton of \cref{sec:prune} is loaded, the search also skips words that contain a
shortcut; the run of \cref{thm:20} and the computations of \cref{thm:tau} were made without it. The search stops at a
cap on the number of paths and at a node budget. One \emph{collection} calls \Algref{alg:collect}
for $L=a,a+1,a+2$ in this order on an initially empty list $P$; the cap bounds the number of entries of
$P$ over the three lengths, and the budget is set once at the start of the collection and shared by
the three calls. A new collection starts again from an empty list; since the search order is
deterministic and the cap and budget never decrease from one stage of \textsc{CoverPerRemainder} (\Algref{alg:check}) to
the next, it reproduces the list of the previous stage as a prefix. Within \textsc{CoverPerRemainder}
the program takes the reference path for $k_p$ from the first entry of each new list, so
it checks that this entry is $p_0$ and stops with an error otherwise. The entry could differ only
because these collections have a far smaller budget than the search for $p_0$; since a coset is recorded only after it has been processed
completely, the audit of \cref{sec:audit} shows that every recorded coset passed this check. \textsc{CoverWide} needs no such check, since
it never reads $p_0$ from its list. Neither the cap nor the budget affects the
correctness of a bound, only the number of remainders left over (or, through the check above,
whether the coset is recorded): discarding a valid phase-1 path,
for instance because the automaton rejects it, can only weaken the cover and leave more positions
for individual search.

\begin{algorithm}[!htb]
\caption{\textsc{CollectPaths}$(x,g,L,w,q)$: phase-1 paths of length exactly $L$ that enter $H$ only at their end}\label{alg:collect}
\begin{algorithmic}[1]
\Require a position $x$ reached by the word $w$ of length $g$, the target length $L$, the automaton state $q$; the shared list $P$, the cap, the node budget and the flags \textit{keepAll}, \textit{noEndWide};
\Ensure the paths of length exactly $L$ that extend $w$ and enter $H$ only at their end, each with its endpoint, appended to $P$ until the cap or the budget is reached;
\If{$|P|\ge\mathit{cap}$ \textbf{or} $\mathit{budget}\le0$} \Return \EndIf
\State $\mathit{budget}\gets\mathit{budget}-1$
\If{$g+D(x)>L$} \Return \EndIf \Comment{prune}
\If{$D(x)=0$} \Comment{$x\in H$: the path stops here}
   \If{$g=L$ \textbf{and} (\textit{keepAll} \textbf{or} $x\notin\{\text{endpoints of }P\}$)} append $(w,x)$ to $P$ \EndIf
   \State \Return
\EndIf
\ForAll{moves $m=0..15$}
   \If{$g>0$ \textbf{and} $m=w_{g-1}\oplus1$} \Continue \EndIf \Comment{no immediate undo}
   \If{\textit{noEndWide} \textbf{and} $g+1=L$ \textbf{and} $m\ge8$} \Continue \EndIf \Comment{such paths enter $H$ earlier}
   \State $q'\gets\delta_{\mathcal A}(q,m)$; \textbf{if} $q'=\textsc{dead}$ \textbf{then} \Continue
   \State \textsc{CollectPaths}$(x\,m,\ g+1,\ L,\ w\,m,\ q')$
\EndFor
\Analysis{each call does $O(|S|)$ work besides its children, and the endpoint test takes expected $O(1)$
time with a hash set; the number of calls is at most the budget and at most the number
$\sum_{i\le L}16\cdot15^{\,i-1}$ of words of length at most $L$ without an immediate undo. The space
is $O(L)$ for the recursion and $O(\mathit{cap}\cdot L)$ for $P$.}
\end{algorithmic}
\end{algorithm}

How $F_{\mathcal P}$ is evaluated depends on the number of dangerous remainders. Elements of $H$ are
multiplied without moves: by \cref{lem:H} an element of $H$ is determined by its corners, midges and
centres, so the product \textsc{Compose}$(t,k_p)$ is computed by composing these parts as in
\eqref{eq:action}, and it is looked up in the table of $\dH$ at the index
\[
\iota(x)=\bigl((\mathrm{rank}_6(\mu)\cdot32+f_{0..4})\cdot24+\mathrm{rank}_4(z)\bigr)\cdot81+\textstyle\sum_i3^{3-i}c_i ,
\]
where $f_{0..4}$ is read as a $5$-bit number and $\mathrm{rank}_6$, $\mathrm{rank}_4$ are Lehmer codes.
For $a\le11$ there are at most $238{,}119$ dangerous remainders, and for each one $F_{\mathcal P}(t)$
is computed in this way, adding paths in stages until $F_{\mathcal P}(t)\le U$ or the paths are
exhausted (the function \textsc{CoverPerRemainder} of \Algref{alg:check} in \cref{sec:results}).

For $a\ge12$ the dangerous remainders are most of $H$, and the layers of \cref{lem:layers} are
computed on all of $H$ at once by \Algref{alg:bitpre}. There $\mathit{dense}(\iota(x))$ is the position
of $x$ in the breadth-first list of $H$, which numbers the elements of $H$ consecutively. A subset
of $H$ is stored as a bitmap with one $128$-bit word for each of the $11{,}520\cdot12$ states $(\eta,z)$
of the midges and centres, $\eta=(\mu,f)$, and in that word one bit, number $\sum_i3^{3-i}c_i$, for each of
the $81$ corner twist vectors; precisely $27$ of these $81$ bits represent elements of $H$, those
with $\sum_ic_i=\varphi(z)$ (\cref{lem:H}). An element $x$ with dense number
$\mathit{dense}(\iota(x))$ is stored at word $(\eta,z)$ and bit $\sum_i3^{3-i}c_i$ read off from $x$; the
breadth-first list gives the inverse map. Left multiplication by a wide turn $g$ acts on the three parts
separately, through tables $\mathrm{BE}_g$, $\mathrm{BZ}_g$ and $\mathrm{BT}_g$ for the midge state,
the centre state and the corner twists; so on the bitmap it moves whole words and permutes the $81$
bits inside a word by shifts and masks. This is the analogue of the prepass of
\cite{rokicki2013diameter}.

\begin{algorithm}[!htb]
\caption{\textsc{CoverWide}$(x_C,p_0,U)$: the layers of \cref{lem:layers} on a bitmap of $H$}\label{alg:bitpre}
\begin{algorithmic}[1]
\Require a representative $x_C$ of a coset of depth $a\ge12$, its reference path $p_0$, the bound $U$;
\Ensure the set of dangerous remainders $t$ with $F_{\mathcal P}(t)>U$; and, on request, a word of length at most $U$ for any other remainder;
\State $\mathcal P\gets$ \textsc{CollectPaths} for $L=a,a+1,a+2$ with \textit{keepAll} and \textit{noEndWide}; $\mathit{src}_p\gets\mathit{dense}\bigl[\iota(k_p^{-1})\bigr]$
\State $\Lambda_a\gets\{\mathit{src}_p:\ell_p=a\}$
\For{$L=a+1,\dots,U$} $\Lambda_L\gets\textsc{Expand}(\Lambda_{L-1})\cup\{\mathit{src}_p:\ell_p=L\}$ \EndFor
\State \Return $\{t:\ \dH(t)>U-a,\ t\notin\Lambda_U\}$ \Comment{dangerous and not covered}
\Statex
\Function{Expand}{$X$} \Comment{$X\cup\bigcup_{g}gX$}
  \State $Y\gets$ a copy of $X$ \Comment{$X$ is only read until $Y$ is complete}
  \ForAll{wide turns $g$, midge states $\eta$, centre states $z$ with $X[\eta,z]\ne0$}
     \State $Y[\mathrm{BE}_g[\eta],\mathrm{BZ}_g[z]]\ \mathrel{|}=\ \textsc{Twist}(g,X[\eta,z])$
  \EndFor
  \State \Return $Y$
\EndFunction
\Function{Twist}{$g,x$} \Comment{add $\mathrm{BT}_g[k]$ to digit $k$ (the digit of corner $3-k$), for each $k$}
  \For{$k=0..3$, repeated $\mathrm{BT}_g[k]$ times}
    \State $x\gets\bigl((x\wedge M_{k,0})\ll3^k\bigr)\vee\bigl((x\wedge M_{k,1})\ll3^k\bigr)\vee\bigl((x\wedge M_{k,2})\gg2\cdot3^k\bigr)$
  \EndFor
  \State \Return $x$ \Comment{$M_{k,v}$: bits whose digit $k$ equals $v$}
\EndFunction
\Statex \textbf{Certificate for $t\in\Lambda_U$}: find the least $L$ with $t\in\Lambda_L$; while $t$ is
not a source of length $L$, either $t\in\Lambda_{L-1}$ (decrease $L$) or some $y=g^{-1}t\in\Lambda_{L-1}$
(record $g$, set $t\gets y$, decrease $L$); the word is the source's path followed by the recorded
wide turns, inverted, in reverse order.
\Analysis{a bitmap has $W=11{,}520\cdot12=138{,}240$ words. \textsc{Expand} reads each word once for each of
the $8$ wide turns, and \textsc{Twist} applies at most $8$ rounds of shifts and masks, so each layer
takes $O(W)$ word operations and the $U-a\le8$ layers together take $O\bigl((U-a)\,W\bigr)$; the final
scan takes $O(|H|)$, and \textsc{CollectPaths} is analysed in \Algref{alg:collect}. The space is $U-a+1$ bitmaps of $W$ words, kept for the
certificates, the tables $\mathit{dense}$ and $\dH$, each with one entry for each of the
$720\cdot32\cdot24\cdot81$ values of $\iota$, and the list $\mathcal P$.}
\end{algorithmic}
\end{algorithm}

For the unique depth-$14$ coset $\tau$ and its two siblings $\tau_1,\tau_2$ (the cosets with the same
relative wing permutation $u$ and $\delta=1,2$, of depth $13$ by \ref{c:p1}), we evaluate
$F_{\mathcal P}$ for the set $\mathcal P$ of \emph{all} phase-1 paths of lengths $a$ to $a+2$ (for
$\tau$ in \cref{thm:tau}, $a$ to $a+3$). They are enumerated, without a cap, a budget or the shortcut test, by a depth-first search over all
words in which no letter is followed by its inverse; the search is pruned only by the depth table
$D$, which by \ref{c:p1} loses no path. Omitting the words with a factor $g\,g^{-1}$ loses nothing: deleting such factors
gives a shorter word for the same element, hence with the same $k_p$, and its length is still at
least $a$.

\section{Search}\label{sec:search}

The positions whose remainder satisfies $F_{\mathcal P}(t)>20$ are decided one at a time by
\textsc{SolveLE}$(s,U)$, \Algref{alg:solve}. It is iterative deepening \cite{korf1985} with the
phase-1 depth table $D$, exact by \ref{c:p1}, as lower bound. It accepts a node $x\in H$ at depth $g$ when $g+\dH(x)\le U$, and
then returns the word read so far followed by a shortest wide-turn word for $x$; a node in $H$ that
it does not accept is expanded further. Without care it would visit the same position many times
through different words. Two reductions, the second optional, avoid most of these repetitions without skipping a shortest
solution.

The first uses the commuting moves. Turns at one vertex commute, so the search moves in
\emph{syllables} $s_v^i d_v^j$ with $(i,j)\in\{0,1,2\}^2\setminus\{(0,0)\}$, eight per vertex, of
length $[i\ne0]+[j\ne0]$ and written with the shallow letter first, and it never uses two syllables
at the same vertex in a row.

\subsection{Canonical words and shortcuts}\label{sec:prune}

The second reduction follows Taylor and Korf \cite{taylorkorf1993}. Number the moves of $S$ as
$8\,\mathrm{type}+2\,\mathrm{vertex}+\mathrm{inv}$, with type $0$ for shallow and $1$ for wide, so
that $g\oplus1$ is the inverse of $g$, and order words by length and then lexicographically. The
\emph{canonical} word of an element of $G$ is its lexicographically first word among its shortest
representatives, that is, its least word in this length-first order; every factor of a canonical
word is canonical. A \emph{shortcut} is a non-canonical word $w$ whose
prefix and suffix of length $|w|-1$ are canonical. A shortest non-canonical factor of a
non-canonical word is a shortcut, so a word is canonical if and only if it contains no shortcut. A
breadth-first search of $G$ to depth $7$ that keeps the least word of each element finds the $258{,}714$
shortcuts of length at most $7$, and they are compiled into an Aho--Corasick automaton $\mathcal A$
\cite{ahocorasick1975}, with transition function $\delta_{\mathcal A}$ and initial state $q_0$, that
reaches a dead state exactly when the word read so far contains one of them. When the automaton is loaded, the search abandons
such words; when it is not, $\delta_{\mathcal A}$ is the constant map to $q_0$, which is never dead,
and nothing is pruned. The run of \cref{thm:20} and the computations of \cref{thm:tau} were made
without the automaton.

\begin{algorithm}[!htb]
\caption{\textsc{SolveLE}$(s,U)$: exhaustive two-phase search}\label{alg:solve}
\begin{algorithmic}[1]
\Require a position $s$ and a bound $U$; the tables $D$ and $\dH$ and the automaton $\mathcal A$;
\Ensure \textbf{true} and a word $w$ with $s\cdot w=e$ and $|w|\le U$; or \textbf{false}, in which case $d(s)>U$ (\cref{lem:complete});
\For{$L=D(s),\dots,U$}
  \State $w\gets$ \textsc{Dfs}$(s,0,L,\bot,q_0)$
  \If{$w\ne\textbf{none}$} \Return \textbf{true} and $w$ \Comment{$s\cdot w=e$ and $|w|\le U$} \EndIf
\EndFor
\State \Return \textbf{false} \Comment{no solution of length at most $U$ exists, by \cref{lem:complete}}
\Function{Dfs}{$x,g,L,v_{\text{prev}},q$} \Comment{a word $w$ with $x\cdot w=e$ and $g+|w|\le U$, or \textbf{none}}
  \State \textbf{if} $g+D(x)>L$ \textbf{then return none}
  \If{$D(x)=0$ \textbf{and} $g+\dH(x)\le U$} \Return \textsc{WideWord}$(x)$ \EndIf
  \ForAll{vertices $v\ne v_{\text{prev}}$, syllables $y$ at $v$ with $g+|y|\le L$}
     \State $q'\gets\delta_{\mathcal A}(q,y)$; \textbf{if} $q'=\textsc{dead}$ \textbf{then} \Continue
     \State $w\gets$ \textsc{Dfs}$(x\,y,\,g+|y|,\,L,\,v,\,q')$
     \If{$w\ne\textbf{none}$} \Return $y\,w$ \EndIf
  \EndFor
  \State \Return \textbf{none}
\EndFunction
\Function{WideWord}{$x$} \Comment{$x\in H$; a wide-turn word of length $\dH(x)$ that solves $x$}
  \State $w\gets\langle\rangle$
  \While{$\dH(x)>0$}
    \State choose a wide turn $g$ with $\dH(x\,g)=\dH(x)-1$; $w\gets w\,g$; $x\gets x\,g$
  \EndWhile
  \State \Return $w$
\EndFunction
\Analysis{a node has at most $32$ children at the root and $24$ elsewhere (eight syllables at each
vertex other than the previous one), and every syllable has length at least $1$, so the iteration
with bound $L$ visits at most $\sum_{k=1}^{L}32\cdot24^{\,k-1}<\tfrac{32}{23}\,24^{L}$ nodes. Summing
this geometric bound over $L\le U$, the worst-case time is $O(24^{U})$, exponential in $U$; the
pruning by $D$ makes the searches of the run far smaller. \textsc{WideWord} makes at most
$8\,\dH(x)$ table lookups, that is, time $O(\dH(x))$. The space is $O(U)$ for the
recursion, besides the fixed tables.}
\end{algorithmic}
\end{algorithm}

\begin{lemma}\label{lem:complete}
Assume that the table $\dH$ is exact, computation \ref{c:H}. Every word that \textsc{SolveLE}$(s,U)$
returns solves $s$ and has length at most $U$. If, in
addition, \ref{c:p1} and \ref{c:rules} hold and $d(s)\le U$, then \textsc{SolveLE}$(s,U)$ returns
\textbf{true} with a word. Consequently, under these assumptions, if it returns \textbf{false} then
$d(s)>U$.
\end{lemma}
\begin{proof}
The search accepts a node $x\in H$ at depth $g$ only if $g+\dH(x)\le U$, and then appends a
wide-turn word of length $\dH(x)$ that solves $x$; it exists because a wide turn that begins a
shortest wide-turn word for $x$ lowers $\dH$ by one. So a returned word solves $s$ and has length at
most $U$.

Now let $d=d(s)\le U$ and let $v$ be the canonical word with $s\cdot v=e$. (a) $v$ is in syllable
form: a maximal run of letters at one vertex equals some $s_x^id_x^j$, which is not $e$ and has
length $[i\ne0]+[j\ne0]$ because $v$ is shortest, and has its shallow letter first because $v$ is
least. (b) No prefix is pruned: for a prefix of length $g$ ending at $x$, the rest of $v$ solves $x$,
so $D(x)=a(x)\le d(x)\le d-g$, using \ref{c:p1}; for $g=0$ this shows that the iteration with bound $d$ takes place.
(c) The automaton does not cut $v$, since every prefix of $v$ is canonical and, by \ref{c:rules},
every word the automaton rejects contains a listed shortcut, which is non-canonical. (d) At the end of $v$ the
search reaches $e\in H$ with $g=d\le U$ and $\dH(e)=0$, so it accepts there, if not earlier.
\end{proof}

\section{Symmetry}\label{sec:symmetry}

The group $G$ acts faithfully on $40$ \emph{points}: the $12$ wing places, the $12$ frame points
$2j+i$ (on which $s$ acts by $\mathrm{Fr}_s$), the $12$ twist states $(i,c)$ of the corners (on which
$s$ acts by $(i,c)\mapsto(i,c+c_i)$) and the $4$ centre places. Let $\pi$ be a permutation of the
$16$ moves and $\phi$ a permutation of the points that preserves the four types, with
$\phi\circ g=\pi(g)\circ\phi$ for all moves $g$. Then $\sigma(s)=\phi\circ s\circ\phi^{-1}$ is an
automorphism of $G$ with $\sigma(g)=\pi(g)$, and so it maps each word to a word of the same length.
We call an automorphism obtained in this way a \emph{symmetry}; it is determined by $\pi$.

\begin{lemma}\label{lem:sym}
Let $\sigma$ be an automorphism of $G$ that permutes the moves and maps wide turns to wide turns.
Then for every $s\in G$: $d(\sigma s)=d(s)$, $\sigma(Hs)=H\sigma(s)$ and $a(\sigma s)=a(s)$. In
particular the cosets $Hs$ and $H\sigma(s)$ have the same maximum distance.
\end{lemma}
\begin{proof}
If $s\cdot g_1\cdots g_n=e$ then $\sigma(s)\cdot\sigma(g_1)\cdots\sigma(g_n)=e$, so
$d(\sigma s)\le d(s)$, and $\sigma^{-1}$ gives equality. $\sigma(H)$ is generated by the images of
the wide turns, which are the wide turns, so $\sigma(Hs)=H\sigma(s)$. Likewise $s\cdot v\in H$ if
and only if $\sigma(s)\cdot\sigma(v)\in H$, so $a(\sigma s)=a(s)$.
\end{proof}

\begin{proposition}\label{prop:sym}
The $24$ elements of the tetrahedral group $T_d$ induce symmetries, and these preserve the turn
type; among the $48$ candidate move permutations that respect vertices and turn types, exactly these
$24$ admit a point permutation $\phi$. The $692{,}282{,}625$ cosets of depth at least $9$ fall into
$28{,}855{,}119$ orbits under them, and the orbit of $\tau$ is $\{\tau\}$.
\end{proposition}
\begin{proof}
Each of the $12$ rotations of the tetrahedron maps the puzzle onto itself, permutes the vertices by
an even permutation, and maps each turn to the turn of the same type at the image vertex, in the
same direction; each of the $12$ orientation-reversing symmetries, the $6$ reflections and the $6$
rotoreflections, does the same with an odd permutation and reversed directions. So each element of $T_d$ gives a pair $(\pi,\phi)$ as above. For each of the $4!\cdot2=48$
candidate permutations $\pi$ (a permutation of the vertices, with the directions reversed or not)
the equations $\phi\circ g=\pi(g)\circ\phi$ were solved by propagation, since the image of one point
determines the images of its orbit under the moves; solutions exist for exactly these $24$, and they
satisfy the equations on every point and move (computation (C5)). The symmetries form a group of
order $24$, which by \cref{lem:sym} acts on the cosets of depth at least $9$. By the orbit--stabilizer
theorem \cite{rotman1995} every orbit has at most $24$ elements, so there are at least
$\lceil692{,}282{,}625/24\rceil=28{,}845{,}110$ orbits; an enumeration of all these cosets, applying
the $24$ symmetries to a full representative position of each, gives exactly $28{,}855{,}119$
(\cref{sec:audit}; on counting orbits see \cite{neumann1979}). By depth $9,10,\dots,14$ these are
$4{,}382{,}097$, $12{,}142{,}813$, $11{,}176{,}029$, $1{,}153{,}020$, $1{,}159$ and $1$ orbits. Since $\tau$ is the only coset of
depth $14$ and symmetries preserve depth, its orbit is $\{\tau\}$.
\end{proof}

On invariants a symmetry acts by $u\mapsto\phi_{\mathrm w}u\phi_{\mathrm w}^{-1}$, where
$\phi_{\mathrm w}$ is the relabelling of the wings, and by a fixed map $\delta\mapsto\sigma(\delta)$, the twist sum of the image of the
representative of \cref{sec:results}. The run uses this
formula only to decide which coset of an orbit to process; the proof does not rely on it, because
the audit of \cref{sec:audit} recomputes the orbits from full positions.

\section{The run}\label{sec:results}

With $U=20$, every coset has $a\le14<U$ (\cref{prop:p1}), and the run processes each orbit of cosets of depth $a\ge9$ through its coset of smallest
index, by \Algref{alg:check}. It takes a representative $x_C$ of the coset (midges and centres at home,
wings given by $u$, one corner twisted by $\delta$), sets $a=D(x_C)$, and takes as $p_0$ the first
shortest phase-1 path in the search order. This search has a node budget of $2^{40}$. A shortest phase-1 path that it can return always
exists: if $p$ is a shortest phase-1 path, no shorter word spells the same element, so the
canonical word of that element (\cref{sec:prune}) is again a shortest phase-1 path; it contains no
shortcut, and it enters $H$ only at its end, since an earlier entry would give a shorter phase-1 path.
This argument uses \ref{c:p1}, and \ref{c:rules} when the automaton is loaded, but the proof needs
neither: had no path been returned, whether because the budget ran out or because the pruning removed every
path, the program would have stopped with an error and not recorded the coset, and the audit of \cref{sec:audit} shows
that every orbit was recorded.
The run then
computes the remainders $t$ with $F_{\mathcal P}(t)>U$ (\cref{sec:cover}), and runs
\textsc{SolveLE}$(s,U)$ on the position $s=t\cdot p_0^{-1}$ of each. A position for which it returns
\textbf{false} is reported.

\begin{algorithm}[!htb]
\caption{\textsc{CheckCoset}$(C,U)$}\label{alg:check}
\begin{algorithmic}[1]
\Require a coset $C$ of depth at least $9$, given by its invariant, and the bound $U$;
\Ensure $C$ is recorded as checked, after every position of $C$ that is not shown to have $d\le U$ has been printed; or an error, and $C$ is not recorded;
\State $(u,\delta)\gets$ invariant of $C$; $\mathit{idx}\gets3\,\mathrm{rank}(u)+\delta$
\ForAll{symmetries $\sigma$}
   \If{$3\,\mathrm{rank}(\phi_{\mathrm w} u\phi_{\mathrm w}^{-1})+\sigma(\delta)<\mathit{idx}$} \Return \EndIf \Comment{not the smallest index in its orbit}
\EndFor
\State $x_C\gets$ representative; $a\gets D(x_C)$
\State $p_0\gets$ first path of \textsc{CollectPaths}$(x_C,0,a,\langle\rangle,q_0)$ with cap $1$ and budget $2^{40}$
\If{no path was returned} \textbf{stop with an error} \Comment{coset not recorded}\EndIf
\State $r\gets U-a$
\If{$r\le8$} $B\gets$ \textsc{CoverWide}$(x_C,p_0,U)$ \Comment{\Algref{alg:bitpre}}
\Else \ $B\gets$ \textsc{CoverPerRemainder}$(x_C,p_0,U)$
\EndIf
\ForAll{$t\in B$} \Comment{remainders not covered}
   \State $s\gets t\cdot p_0^{-1}$ \Comment{the inverses of the letters of $p_0$, last letter first}
   \If{\textbf{not} \textsc{SolveLE}$(s,U)$} \textbf{print} \textsc{Counterexample}$(s)$ \EndIf
\EndFor
\State record $C$ as checked
\Statex
\Function{CoverPerRemainder}{$x_C,p_0,U$}
  \State $r\gets U-a$; $B\gets\{t\in H:\dH(t)>r\}$ (precomputed, deepest first); $\mathit{tested}\gets1$
  \ForAll{caps $n_i\in(2,8,m,4m)$ \textbf{while} $B\ne\emptyset$} \Comment{$m=8$ if $r\ge10$ (the repeated cap is skipped), $m=32$ if $r=9$}
     \State $P\gets\textsc{CollectPaths}$ for $L=a,a+1,a+2$ with cap $n_i$; \textbf{if} $P[0]\ne p_0$ \textbf{stop with an error}
     \ForAll{$p\in P[\mathit{tested}..]$} $k_p\gets p_0^{-1}p$ \Comment{an element of $H$}\EndFor
     \ForAll{$t\in B$, $p\in P[\mathit{tested}..]$}
        \If{$\ell_p+\dH[\iota(\textsc{Compose}(t,k_p))]\le U$} remove $t$ from $B$ \EndIf
     \EndFor
     \State $\mathit{tested}\gets|P|$
  \EndFor
  \State \Return $B$
\EndFunction
\Analysis{the symmetry test ranks one permutation for each of the $24$ symmetries, each in time
$O(n^2)$, and the search for $p_0$ visits at most $2^{40}$ nodes.
\textsc{CoverPerRemainder} makes $O(|B|\cdot|P|)$ compositions and lookups, with
$|B|\le238{,}119$ and $|P|\le4m\le128$, and \textsc{CoverWide} is analysed in \Algref{alg:bitpre}; then
\textsc{SolveLE} is called once for each remainder left over. Every path has length at most
$a+2\le2a$, so the space is $O(|B|+|P|\,a)$ besides
that of \textsc{CoverWide} and \textsc{SolveLE}.}
\end{algorithmic}
\end{algorithm}

\begin{theorem}\label{thm:sound}
If a run with bound $U$ processes every orbit of cosets with $a>U-12$ and reports no position, then
$\GN\le U$.
\end{theorem}
\begin{proof}
Throughout we assume \ref{c:order}--\ref{c:H}, \ref{c:sym}, and the check of the layer computation
on all single products described in \cref{sec:verify}; neither \ref{c:p1} nor
\ref{c:rules} is needed. The only property of $D$ used is that $D(x)=0$ exactly when $x\in H$, which
holds because \Algref{alg:p1} writes $0$ only at the index of $(\id,0)$, and by
\cref{lem:H,thm:coset} that index belongs exactly to the positions of $H$; an inexact $D$ elsewhere
can only make \textsc{CollectPaths} miss paths, make the program stop with an error, or make
\textsc{SolveLE} return false, and the last would report a position. Cosets with $a\le U-12$ are settled by \eqref{eq:twophase}. In a processed coset the run sets
$a=D(x_C)$, and $p_0$ has length exactly $a$, since \textsc{CollectPaths} returns only paths of
length $L=a$; every source of \Algref{alg:bitpre} has length at least $a$, so \cref{lem:layers} applies with this
$a$, since its proof uses only that every path of $\mathcal P$ has length at least $a$. \Algref{alg:bitpre}
computes these layers exactly: \textsc{Expand} maps a bitmap bit by bit, \textsc{Twist} permutes the
$81$ bits of a word and sends bits of elements of $H$ to such bits, and the image of every single
element under every wide turn was checked against left multiplication (\cref{sec:verify}), so
$\textsc{Expand}(X)=X\cup\bigcup_g gX$ for every $X\subseteq H$. A position $s$ whose
remainder $t$ has $\dH(t)\le U-a$ satisfies $d(s)\le a+\dH(t)\le U$ by \cref{lem:cover} with
$p=p_0$ (if $a>U$ there is no such remainder). For every other remainder, either $F_{\mathcal P}(t)\le U$, and then
$d(s)\le U$ by \cref{lem:cover}, or the position was searched; as it was not reported,
\textsc{SolveLE} returned a word, which solves $s$ in at most $U$ moves by the first statement of
\cref{lem:complete}. Every coset in the orbit of a processed coset has the
same maximum distance by \cref{lem:sym}.
\end{proof}

\begin{theorem}\label{thm:tau}
Every position of $\tau$ can be solved in at most $20$ moves.
\end{theorem}
\begin{proof}[Computation (C7)]
Let $\mathcal P$ be the set of phase-1 paths from $\tau$ into $H$ of lengths $14$ to $17$ in which no
letter is followed by its inverse; there are $31{,}104$, $2{,}768{,}976$, $125{,}655{,}984$ and $3{,}978{,}998{,}112$ of them, with
$1{,}597{,}888$ distinct endpoints in all. Evaluating the layers of \cref{lem:layers} gives
$|\Lambda_{19}|=3{,}732{,}245$ and $|\Lambda_{20}|=3{,}732{,}480=|H|$. Hence $F_{\mathcal P}(t)\le20$
for every remainder $t$, and every position of $\tau$ has distance at most $20$ by \cref{lem:cover}.
By \cref{sec:cover} and \ref{c:p1}, $F_{\mathcal P}$ is the same as for the set of all phase-1
paths of these lengths. With the lengths $14$ to $16$ only, $F_{\mathcal P}\le20$ holds on
all but $11$ remainders, and \textsc{SolveLE} solves those $11$ within $20$; so the two
computations reach the same conclusion.
\end{proof}

\begin{theorem}\label{thm:20}
$\GN(G,S)\le20$.
\end{theorem}
\begin{proof}
By \ref{c:p1} the cosets with $D\ge9$ are exactly those of depth at least $9$; under the
symmetries, which are automorphisms by \ref{c:sym}, they form $28{,}855{,}119$ orbits. The run with
$U=20$ processed every orbit except $\{\tau\}$ and reported no position (\ref{c:run},
\cref{sec:audit}), and $\tau$ is settled by \cref{thm:tau}. The argument of \cref{thm:sound} then
gives $\GN\le20$, the cosets of depth at most $8$ being settled by \eqref{eq:twophase}.
\end{proof}

\subsection{Completeness of the enumeration}\label{sec:audit}

The run was split over many machines. It records a coset only after the coset is completely
processed, and it reports a position before it records the coset; so a part of the run that is
interrupted and resumed loses neither a coset nor a report, provided the output of every part is
read. No part reported a position. A separate program lists all $692{,}282{,}625$ cosets of depth at
least $9$, applies the $24$ symmetries to a full representative position of each, takes the smallest
coset index in each orbit, and checks that no symmetry changes the depth. Let $M$ be the set of
these orbit minima, $R$ the set of cosets named in the merged completion records of all parts of
the run (which list each coset by its position in the sorted list of indices of depth at least $9$),
and $i_\tau$ the index of $\tau$. The comparison gives
\[
R=M,\qquad |R|=|M|=28{,}855{,}119 .
\]
Every element of $R$ other than $i_\tau$ was recorded by the run itself; the part of the run that
reached $\tau$ was stopped, $i_\tau$ was added to its records by hand after $\tau$ had been settled by
the second computation in the proof of \cref{thm:tau}, and the part was resumed. So the run processed exactly the $28{,}855{,}118$ orbits
$M\setminus\{i_\tau\}$, and the orbit $\{\tau\}$ is accounted for by \cref{thm:tau}. The jobs of the run took \CPUtotal{}
CPU-hours; this excludes the computation of \cref{thm:tau} and the second computation of
\cref{sec:verify}.

\section{The lower bound}\label{sec:lower}\label{sec:lbresults}

A lower bound needs one position and a proof that no shorter word solves it, as in Reid's proof that
the cube's superflip requires $20$ moves \cite{reid1995}.

\subsection{Candidates}\label{sec:candidates}

We take candidates from the unique depth-$14$ coset $\tau$ and its two depth-$13$ siblings
$\tau_1,\tau_2$ with the same relative wing permutation. For each, let $\mathcal P$ be the set of
all phase-1 paths of lengths $a$ to $a+2$. By \cref{lem:cover} the positions with
$F_{\mathcal P}(t)\le19$ are solved in at most $19$ moves by the covering bound, so only positions with
$F_{\mathcal P}(t)\ge20$ can have $d\ge20$. There are $4{,}774$ such positions in $\tau$ and $6{,}613$
in each of $\tau_1$ and $\tau_2$, out of $3{,}732{,}480$.

\begin{figure}[!htb]
\centering
\begin{tikzpicture}[scale=0.78]
\input{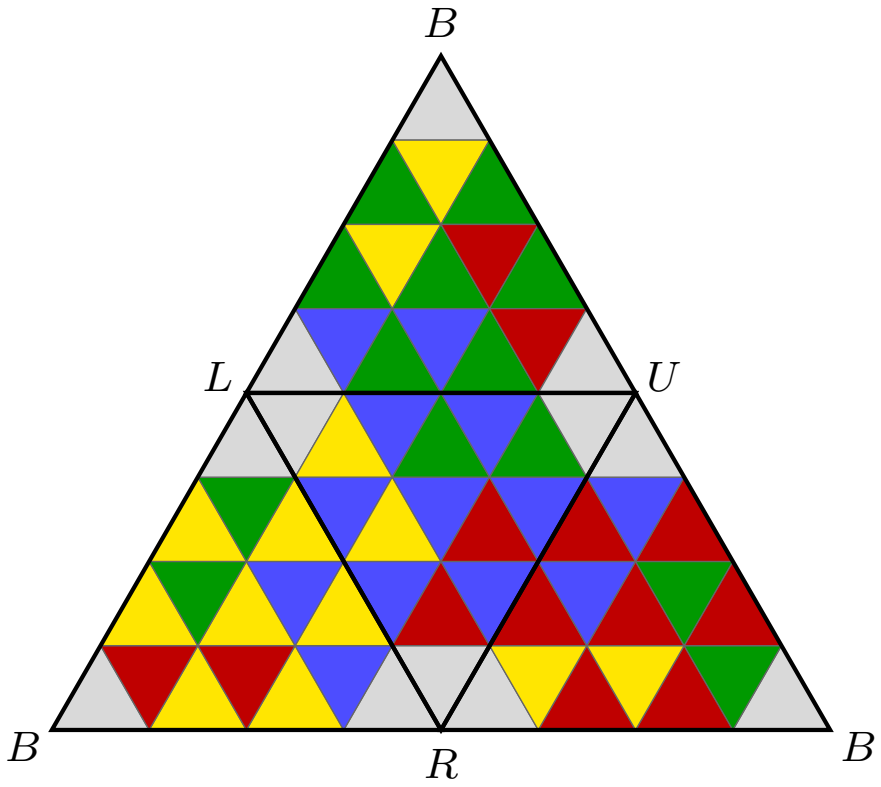}
\end{tikzpicture}
\caption{The twisted superflip $\SF^{+}$, unfolded and seen from outside; the centre triangle is the
face opposite $B$. Colours are those of the solved puzzle; the tips (grey) are not part of the core.
The two stickers of each midge are swapped, and each corner is twisted by a third of a turn in the
same sense.}\label{fig:sf}
\end{figure}

Our witness is the twisted superflip $\SF^{+}$ of \cref{sec:coset} (\cref{fig:sf}). It has
$u=\prod_j(2j\ \,2j{+}1)$ and $\delta=1$, so it lies in $\tau_1$; it keeps every wing on the wrong
side of its midge, and for it the covering bound gives only $d(\SF^{+})\le F_{\mathcal P}(t)=21$. Positions of this kind were first reported to need $20$ moves by Whitmore
\cite{whitmore2019masterpyraminx}, whose example is the superflip with one corner twisted; it does not give a
reproducible exclusion of shorter words.

\subsection{Pattern databases}

The phase-1 depth bounds only the distance to $H$. For the lower bound we add a lower bound on the
distance to $e$ from two quotients of $G$, as in the pattern databases of
\cite{culberson1998,korf1997,felner2004}. Forgetting all pieces but the corners and wings maps $G$
onto $\Kcw=\Z_3^4\times\Alt_{12}$, with $81\cdot239{,}500{,}800=19{,}399{,}564{,}800$ states, and
forgetting all pieces but the midges and centres maps it onto $\Kmc=(\Z_2^5\rtimes\Alt_6)\times\Alt_4$,
with $11{,}520\cdot12=138{,}240$ states; both maps are onto because $G$ is the direct product of
\cref{prop:structure}. Write $\pi_{\mathrm{cw}}\colon G\to\Kcw$ and $\pi_{\mathrm{mc}}\colon G\to\Kmc$ for
these maps. Let $d_{\mathrm{cw}}$ and $d_{\mathrm{mc}}$ be the distances in these quotients
under the $16$ moves, whose maxima, read from the tables verified in \ref{c:lb}, are $14$ and $10$. Let $h(x)$ be the maximum of the distances of
the two quotient images,
$h(x)=\max\bigl(d_{\mathrm{cw}}(\pi_{\mathrm{cw}}x),\,d_{\mathrm{mc}}(\pi_{\mathrm{mc}}x)\bigr)$; each of
the two is at most $d(x)$ (\cref{lem:pdb}).

\begin{lemma}\label{lem:pdb}
$h(x)\le d(x)$ for every $x\in G$. Hence in a search for $s$ with bound $T$, cutting a node $x$ at depth $g$
with $g+h(x)>T$ removes no word of length at most $T$ that solves $s$.
\end{lemma}
\begin{proof}
The moves act on each piece type separately, so each of the projections $q=\pi_{\mathrm{cw}},\pi_{\mathrm{mc}}$ satisfies
$q(x\cdot m)=q(x)\cdot m$ and sends $e$ to the identity of its quotient. A word that solves $x$ therefore solves $q(x)$, and
the distance of $q(x)$ in its quotient ($d_{\mathrm{cw}}$ or $d_{\mathrm{mc}}$) is at most $d(x)$.
If a solving word of length at most $T$ passes through $x$ at depth $g$, the rest of it solves $x$,
so $g+h(x)\le g+d(x)\le T$ \cite{hart1968,pearl1984}.
\end{proof}

The search reads a stored table of $d_{\mathrm{cw}}$ and a table of $d_{\mathrm{mc}}$. The next lemma is a test,
local to each entry, that proves a stored table equal to the true distance without trust in the
program that built it.

\begin{lemma}\label{lem:table}
Let $K$ be a finite set on which every move $g$ acts by a bijection with $(x\cdot g)\cdot g^{-1}=x$,
let $e_K\in K$, and let $d_K(x)$ be the least length of a word $v$ with $x\cdot v=e_K$. Let
$\Theta:K\to\{0,1,2,\dots\}$ satisfy, for all $x\in K$ and all moves $g$: (a)
$\Theta(x)\le\Theta(x\cdot g)+1$; (b) $\Theta(x)=0$ if and only if $x=e_K$; (c) if $\Theta(x)>0$
then $\Theta(x\cdot g')=\Theta(x)-1$ for some move $g'$. Then $\Theta=d_K$.
\end{lemma}
\begin{proof}
$\Theta\ge d_K$ by induction on $\Theta(x)$, using (b) and (c). For $\Theta\le d_K$, let
$x\cdot g_1\cdots g_n=e_K$ with $n=d_K(x)$ and $x_i=x\cdot g_1\cdots g_i$; by (a),
$\Theta(x_{i-1})\le\Theta(x_i)+1$, so $\Theta(x)\le\Theta(e_K)+n=n$ by (b).
\end{proof}

These tables pass this test at every state and every move (computation (C8)), so the $h$ read
from them is the $h$ of \cref{lem:pdb}. A search that uses only this cut and the syllable form is
already exhaustive.

\begin{corollary}\label{cor:plain}
Call a word \emph{reduced} if it is a product of syllables in which consecutive syllables are at
different vertices. Let $T\ge0$ and $s\in G$. If no reduced word $v$ of length at most $T$ satisfies
$s\cdot v=e$ and $g+h(x)\le T$ for every prefix of $v$, of length $g$ and ending at $x$, then
$d(s)>T$.
\end{corollary}
\begin{proof}
If $d(s)\le T$, the canonical word $v$ for $s$ is reduced by step (a) of the proof of
\cref{lem:complete}, has length $d(s)\le T$, and satisfies the prefix condition by \cref{lem:pdb}.
\end{proof}

\subsection{The twisted superflip and the Main Theorem}

\begin{theorem}\label{thm:lb20}
$d(\SF^{+})=20$. Hence $\GN(G,S)\ge20$.
\end{theorem}
\begin{proof}[Computation (C8)]
A depth-first search enumerated every reduced word of length at most $19$ all of whose prefixes
satisfy $g+h(x)\le19$, with $h$ read from tables that pass the test of \cref{lem:table}. None of
them solves $\SF^{+}$, so $d(\SF^{+})\ge20$ by \cref{cor:plain}. Conversely, the word of $20$
letters
\[
d_U\,d_L\,s_B\,d_B^{-1}\,d_R^{-1}\,s_U\,s_L^{-1}\,d_B\,d_R\,s_U\,s_L\,s_R\,d_B\,d_U\,s_L\,d_R^{-1}\,s_B^{-1}\,d_R^{-1}\,d_B\,s_U,
\]
in customary notation
$\mathrm{Uw\ Lw\ B\ Bw'\ Rw'\ U\ L'\ Bw\ Rw\ U\ L\ R\ Bw\ Uw\ L\ Rw'\ B'\ Rw'\ Bw\ U}$,
solves $\SF^{+}$, as one checks by applying \eqref{eq:action} letter by letter.
\end{proof}

The lower bound uses only the move tables, \cref{lem:pdb,lem:table} and the enumeration; it uses
neither the cosets of $H$, nor the automaton of \cref{sec:prune}, nor any stored set of visited
positions. The upper bound $d(\SF^{+})\le20$ does not depend on \cref{thm:20}.

\begin{corollary}\label{cor:gn}
$\GN(\Gt,\St)=24$. Each of the $16$ full positions with core $\SF^{+}$ and all four tips misaligned
with their corners has distance $24$.
\end{corollary}
\begin{proof}
By \cref{thm:20,thm:lb20}, $\GN(G,S)=20$, so $\GN(\Gt,\St)=20+4=24$ by \cref{prop:tips}. Each tip
offset $\theta_X$ can take either of the two nonzero values, which gives $2^4=16$ positions; each has
$d(\SF^{+})=20$ and $|\theta|=4$, so its distance is $24$ by \cref{prop:tips}.
\end{proof}

\subsection{Further positions at distance 20}

Candidates were searched with bound $T=19$ in decreasing order of $F_{\mathcal P}$, $\SF^{+}$ first, by a
version of the search that runs on many threads, \Algref{alg:par}. Let \textsc{Dfs}$_T$ be
\textsc{Dfs} with $T$ in place of $U$ in its acceptance test, and \textsc{Dfs}$_T^h$ the same search
that also abandons a node with $g+h(x)>T$. For each iteration bound $L$ the tree of syllable words is
enumerated to depth $3$ syllables with the tests of \textsc{Dfs}$_T^h$, and each surviving node at
depth $3$ becomes a task searched by \textsc{Dfs}$_T^h$.

\begin{algorithm}[!htb]
\caption{\textsc{SolveLEPar}$(s,T)$: one exhaustive search on all threads}\label{alg:par}
\begin{algorithmic}[1]
\Require a position $s$, a bound $T$, the tables $D$, $\dH$ and $h$, the automaton $\mathcal A$, and a number $p$ of worker threads;
\Ensure \textbf{true} if $s$ has a solution of length at most $T$; \textbf{false}, a certificate that $d(s)>T$ (\cref{lem:split});
\For{$L=D(s),\dots,T$}
  \State $\mathcal T\gets\emptyset$; \textit{found}$\gets$\textbf{false}; $\mathit{next}\gets0$ \Comment{reset for each $L$}
  \If{\textsc{EnumPrefix}$(s,0,L,\bot,q_0,3)$} \Return \textbf{true} \EndIf
  \State \textbf{start} the workers with this $L$; each \textbf{repeats}: $i\gets$ \textsc{FetchAdd}$(\mathit{next})$; \textbf{if} $i\ge|\mathcal T|$ or \textsc{AtomicLoad}(\textit{found}) \textbf{stop};
  \Statex \hspace{6em} $(x,g,v,q)\gets\mathcal T_i$; \textbf{if} \textsc{Dfs}$_T^h(x,g,L,v,q)$ \textbf{then} \textsc{AtomicStore}(\textit{found}, \textbf{true})
  \State \textbf{wait} until every worker has stopped
  \If{\textit{found}} \Return \textbf{true} \EndIf
\EndFor
\State \Return \textbf{false} \Comment{certificate: $d(s)>T$}
\Function{EnumPrefix}{$x,g,L,v_{\text{prev}},q,k$}
  \State the tests of \textsc{Dfs}$_T^h$: prune if $g+D(x)>L$ or $g+h(x)>T$; \Return \textbf{true} if $D(x)=0$ and $g+\dH(x)\le T$
  \If{$k=0$} add $(x,g,v_{\text{prev}},q)$ to $\mathcal T$; \Return \textbf{false} \EndIf
  \ForAll{vertices $v\ne v_{\text{prev}}$, syllables $y$ at $v$ with $g+|y|\le L$}
     \State $q'\gets\delta_{\mathcal A}(q,y)$; \textbf{if} $q'=\textsc{dead}$ \textbf{then} \Continue
     \If{\textsc{EnumPrefix}$(x\,y,\,g+|y|,\,L,\,v,\,q',\,k-1)$} \Return \textbf{true} \EndIf
  \EndFor
  \State \Return \textbf{false}
\EndFunction
\Analysis{by \cref{lem:split} the workers visit the same nodes as \textsc{Dfs}$_T^h$, at most $V_L$ in
iteration $L$, so an iteration does $O(V_L+|\mathcal T|)$ work in total, shared among the $p$ workers
when the tasks are balanced, where
$|\mathcal T|\le32\cdot24^2=18{,}432$ prefixes of three syllables. The space is $O(|\mathcal T|)$ for the
tasks and $O(T)$ for the recursion of each worker, besides the fixed tables.}
\end{algorithmic}
\end{algorithm}

\begin{lemma}\label{lem:split}
For every $L$, \Algref{alg:par} finds a solution in iteration $L$ if and only
if \textsc{Dfs}$_T^h(s,0,L,\bot,q_0)$ does, and this holds if and only if
\textsc{Dfs}$_T(s,0,L,\bot,q_0)$ does.
\end{lemma}
\begin{proof}
Each iteration of \Algref{alg:par} starts with an empty task list and the counter at $0$, passes its
own $L$ to the workers, and reads \textit{found} only after every worker has stopped; so, unless a
solution is found, every task is searched to the end with bound $L$. \textsc{EnumPrefix} applies the
same tests as \textsc{Dfs}$_T^h$, including the automaton. Every root-to-node path of the search
tree of \textsc{Dfs}$_T^h$ either ends above depth $3$, where \Algref{alg:par} applies the same
tests, or passes through exactly one node at depth $3$ and continues inside exactly one task with
the same state; so the tasks partition the tree below depth $3$ and the accepting nodes are the
same. If \textsc{Dfs}$_T$ accepts at $x\in H$ at depth $g$, the word to $x$ followed by a shortest
wide-turn word for $x$ solves $s$ within $T$, so by \cref{lem:pdb} no node on the way is cut and
\textsc{Dfs}$_T^h$ accepts at $x$ too; the converse holds because \textsc{Dfs}$_T^h$ visits a subset
of the nodes of \textsc{Dfs}$_T$.
\end{proof}

By \cref{lem:split}, \cref{lem:pdb} and \cref{lem:complete} this search is exhaustive. The runs were
stopped before the candidate lists were exhausted, since the lower bound needs only one position;
they certified $\SF^{+}$ and $20$ further positions at distance $20$ (\cref{tab:certified}). The
searches prove $d\ge20$; that each listed position has $d\le20$ follows from \cref{thm:20}, and for
$\SF^{+}$ also from the explicit word of \cref{thm:lb20}. The
Main Theorem uses only $\SF^{+}$, whose bound comes from search (1) below. The $20$ further positions,
and the counts derived from them below, rest on \Algref{alg:par}, which prunes with $D$ and the
automaton; their negative verdicts therefore also depend on \ref{c:p1}, the exactness of $D$; on
\ref{c:rules}, that every listed shortcut is non-canonical; and on the pattern-database tables used
by that program.

A symmetry with vertex permutation $\pi$ maps a position of \cref{tab:certified} to the position with
corners $c'_{\pi(i)}=\mathrm{sgn}(\pi)\,c_i\bmod3$ and centres $z'=\pi z\pi^{-1}$, and the same midges
and wings. Under the $24$ symmetries the $21$ listed positions fall into seven orbits, of sizes $2$,
$6$, $8$, $8$, $24$, $24$ and $24$, and the union of these orbits is closed under inversion. By
\cref{lem:sym}, the table therefore gives at least $96$ core positions at distance $20$, and, with
the $16$ choices of nonzero tip offsets for each (\cref{prop:tips}), at least $1{,}536$ full positions
at distance $24$. The exact numbers remain open.

\begin{table}[!htb]
\centering\small
\begin{tabular}{@{}lccccl@{}}
\toprule
coset & corners $c$ & centres $z$ & centre perm. & $F_{\mathcal P}$ & remark \\
\midrule
$\tau_1$ ($\delta=1$) & 1111 & 0123 & $\id$ & 21 & $\SF^{+}$\\
             & 1111 & 3210, 2301, 1032 & double transp. & 21 & \\
             & 1101 & 1320 & 3-cycle & 20 & \\
             & 1212 & 1320 & 3-cycle & 20 & \\
             & 1222, 2122 & 3210 & double transp. & 20 & \\
             & 1222 & 1032 & double transp. & 20 & \\
             & 0111 & 0231 & 3-cycle & 20 & \\
\midrule
$\tau_2$ ($\delta=2$) & 2222 & 0123 & $\id$ & 21 & $(\SF^{+})^{-1}$ \\
             & 2222 & 3210, 2301, 1032 & double transp. & 21 & \\
             & 2022, 2220 & 2130 & 3-cycle & 20 & \\
             & 2202 & 1203, 3021 & 3-cycle & 20 & \\
\midrule
$\tau$ ($\delta=0$)   & 1111 & 2130 & 3-cycle & 21 & \\
             & 2222 & 0231, 3102 & 3-cycle & 21 & \\
\bottomrule
\end{tabular}
\caption{The $21$ certified positions at distance $20$. All have the midges and wings of $\SF^{+}$.
Corners are listed as $c_0c_1c_2c_3$ and centres as $z(0)z(1)z(2)z(3)$ in the numbering of
\cref{sec:pieces}. The list is not reduced by symmetry and is not a complete count. Since
$d(s^{-1})=d(s)$, the inverse of each listed position (corners $-c$, centres $z^{-1}$) is also at
distance $20$; nine of these inverses are not in the list, and \cref{lem:sym} gives further
ones.}\label{tab:certified}
\end{table}

The bound $d(\SF^{+})\ge20$ was obtained by four searches, which differ in the pruning data they use.
(1) The search of \cref{cor:plain}, used in the proof and carried out by the separate lower-bound
program of \cref{sec:verify}, prunes with the pattern databases $h$
(both $d_{\mathrm{cw}}$ and $d_{\mathrm{mc}}$) and the syllable form only. (2) \Algref{alg:par}
prunes with $h$, the phase-1 table $D$ and the automaton. (3) \Algref{alg:par} without the pattern
databases prunes with $D$ and the automaton only. (4) A separate IDA* solver \cite{korf1985} prunes
with $h$ and a table of visited positions. All four use the move tables, the encoding of $\SF^{+}$
and the syllable normal form of \cref{lem:complete}. Searches (1) and (3) use disjoint sets of the
three pruning components, so an error in the pattern databases, the automaton or the phase-1 table
cannot affect both. Searches (1)--(3) use no table of visited positions. Search (4) is auxiliary: its
visited-state pruning is not proved here to preserve every continuation, and the proof does not use
it.

\section{Verification}\label{sec:anatomy}\label{sec:verify}

The Main Theorem follows from the statements proved above and the following finite computations,
all of which concern the core.
\begin{enumerate}[label=(C\arabic*),leftmargin=*,nosep]
\item\label{c:order} $|G|=|P|$, by the Schreier--Sims algorithm in two independent models
      (\cref{prop:structure}).
\item\label{c:tables} The move tables satisfy (W) and (S), with the consequences checked as in \cref{sec:coset}, and agree with the second, sticker-level model
      (\cref{sec:coset,sec:verify}).
\item\label{c:H} $|H|=3{,}732{,}480$, its distance profile, and the exactness of the table $\dH$
      (\cref{prop:Hdiam}).
\item\label{c:p1} The depth table $D$ is exact (\cref{prop:p1}).
\item\label{c:sym} The $24$ symmetries satisfy $\phi\circ g=\pi(g)\circ\phi$ on every point and move
      (\cref{prop:sym}).
\item\label{c:run} The run with $U=20$ reported no position and processed every orbit of cosets of
      depth at least $9$ other than $\{\tau\}$
      (\cref{sec:results}).
\item\label{c:tau} The computation of \cref{thm:tau}.
\item\label{c:lb} The tables of $d_{\mathrm{cw}}$ and $d_{\mathrm{mc}}$ pass the test of
      \cref{lem:table}, and the enumeration of \cref{thm:lb20} finds no solution.
\item\label{c:rules} Every word in the list of $258{,}714$ shortcuts of \cref{sec:prune} is
      non-canonical, and the automaton $\mathcal A$ reaches its dead state only on words that
      contain a listed shortcut. This is used only for the further positions of \cref{tab:certified}, not for the
      Main Theorem, and was not checked independently.
\end{enumerate}
The upper bound uses \ref{c:order}--\ref{c:tau}; it does not use the pattern databases. The run of
\cref{thm:20} and the computations of \cref{thm:tau} were made without the automaton, so the upper
bound does not use \ref{c:rules}. The lower bound uses only the move tables, \ref{c:tables} (whose comparison with the sticker-level
model uses the order computation \ref{c:order}), and \ref{c:lb}; its printed solving word
establishes $d(\SF^{+})\le20$ by replay in the move model alone.

The second model of the puzzle was built independently, directly from the geometry, with stickers as points of the
tetrahedron and moves as rotations of half-spaces. By \ref{c:order} the two models generate groups
of the same order $|G|$. For a bijection $\psi$ between the two move sets let $\Gamma$ be the group
generated by the pairs $(g,\psi(g))$; it projects onto both groups, and $|\Gamma|=|G|$ holds exactly
when $g\mapsto\psi(g)$ extends to an isomorphism. Among the $24\cdot2^8$ bijections that preserve the number of layers turned
and send the moves at one vertex to the moves at one vertex, with either direction at each vertex and
number of layers, all but $24$ are excluded because some word has different orders in the two models;
for each of the remaining $24$ the Schreier--Sims algorithm gives $|\Gamma|=|G|$. These $24$ differ from one another by the symmetries
of \cref{prop:sym}; one such isomorphism suffices, so distances in the two models
agree. In the sticker-level model the Schreier--Sims algorithm gives
$|H|=3{,}732{,}480$; since the isomorphism maps wide turns to wide turns, the profile of \cref{tab:H}
holds in both models. Before each part of the run with $U=20$ the program checks the action
of the moves on the invariant on $20{,}000$ random positions, the symmetries on random positions,
the symmetry action on $200{,}000$ random cosets, and the layer computation of \Algref{alg:bitpre}
on all $8\cdot3{,}732{,}480$ single products; it also runs a breadth-first search of $H$ by the layer
computation from the identity, which reaches all $3{,}732{,}480$ elements with diameter $12$ and
agrees with $\dH$ on every seventh element at every level. The search of
\cref{cor:plain} was run on every position within $5$ moves of $e$, $274{,}553$ positions: for a
position at distance $n\ge1$ it finds no solution with $T=n-1$, and for every position it finds one
with $T=n$.

Two programs written afterwards share no code with the programs of the run and of searches
(2)--(4); the only data they read are the $16$ moves and, for the lower-bound program, the table of
$d_{\mathrm{cw}}$; that program tests this table against \cref{lem:table} and rebuilds and tests the
table of $d_{\mathrm{mc}}$ itself. The first computes the upper bound a second time: it rebuilds $H$, its distances and the phase-1 depths and obtains
\cref{tab:H} and the counts of \cref{prop:p1}; it then selects in each symmetry class the least
invariant of depth at least $9$, processes it by \cref{lem:cover} and by search, and so processes
$28{,}855{,}119$ orbits, $\tau$ among them, with no position unresolved; it produced a solving word for a
random sample of the covered positions and for every searched position, replayed all
$825{,}829{,}655$ of these words, and used no record of the first run. The second is
the program that carries out search (1), the enumeration of \cref{thm:lb20}; searches (2)--(4) were
run earlier by the original programs and agree with it. It enumerates for $\SF^{+}$ all reduced
words of length at most $19$ admitted by the cut, without the depth table or the automaton; it finds
none that solves $\SF^{+}$, and finds a solving word of length $20$.

Four limitations remain. All routes to $d(\SF^{+})\ge20$ use the move tables, which are checked
against the sticker-level model. The original run was set to record a solving word for a sample of the covered
positions and for every searched position; the $6{,}566{,}529$ words recorded were replayed in the
piece-level model by a program that shares no code with the run, and each solves its position in at most $20$ moves. In parts of the run that were interrupted,
the words were written through a buffer that was not flushed when the coset was recorded, so words
of positions searched shortly before an interruption may be missing, and the truncated last line of
such a record was skipped in the replay. The upper bound does not depend on these words, and the second computation
replayed all of its own. On source sets other than the breadth-first layers of $H$, the layer
computation was compared with a plain breadth-first search only on a sample; the proof does not
need this comparison, since \textsc{Expand} is a union of the images of single elements, each of
which was checked on all of $H$, and the second computation does not use the bitmap. The IDA* solver of
search (4) stores nodes under a $128$-bit hash, so its verdict is exact only if no two positions it
met share a hash; searches (1)--(3) store no positions, and the proof uses only search (1).

\section{Conclusions and future work}\label{sec:discussion}

We have established that God's number of the Master Pyraminx in the outer-block turn metric is
exactly $24$. This result determines the diameter of the Cayley graph of the puzzle's configuration
group with respect to the outer-block turn generators. A key structural observation is that the four
tips can be treated independently: each misaligned tip contributes exactly one move to the solution
length, while the remaining core puzzle has diameter exactly $20$. Thus, the upper and lower bounds
coincide, providing an exact determination of the maximum number of moves required to solve any
position of the full puzzle.

The main challenge in establishing the upper bound was to improve the previously established two-phase
bound of $26$ turns for the core~\cite{xyzzy2019masterpyraminx}, comprising $14$ phase-1 turns followed by at most $12$ phase-2 turns. We achieve
this reduction to $20$ turns for the core through a combination of coset decomposition, symmetry
reduction, and extensive computer-assisted search. Rather than relying on a single phase-1 solution
for each position, our approach exploits multiple paths into the phase-2 subgroup and charges each
potentially difficult remainder against the best available path. This allows us to establish
improved bounds simultaneously for large sets of positions. We further employ targeted searches to
cover positions not resolved by these combined bounds. For the deepest coset, denoted by $\tau$, we
use all phase-1 paths of lengths $14$ through $17$ to obtain the required coverage. These techniques
substantially reduce the search space that must be examined individually and are central to closing
the gap between the earlier upper and lower bounds.

The matching lower bound is established using the twisted superflip, in which all six middle edge
pieces are flipped in place and all four corners are twisted in the same direction. An exhaustive
search rules out every solution of fewer than $20$ outer-block turns for this core configuration,
demonstrating that the core diameter cannot be smaller than $20$; this matches the computational
lower bound reported by Whitmore~\cite{whitmore2019masterpyraminx}, now with a complete search behind it. Together with the upper-bound
argument, this establishes the exact core diameter and, consequently, God's number of $24$ for the
full Master Pyraminx.

Several interesting questions remain open. First, determining the complete distance distribution of
the core puzzle would provide a much finer characterization of its configuration space beyond its
diameter. In particular, the number of positions at distance exactly $20$ remains to be determined.
Such a characterization could also shed light on the structural properties of configurations that
are hardest to solve. Second, it would be interesting to investigate God's number under alternative
move metrics, including metrics that assign different costs to turns involving different numbers of
layers. These variants may lead to different group-theoretic decompositions and pose new
computational challenges. Finally, the coset-based strategy developed here, particularly the use of
multiple phase-1 paths to establish simultaneous bounds for large collections of positions, may be
applicable to other large permutation puzzles and to the broader problem of determining diameters of
Cayley graphs arising from finitely generated groups.

\section*{Acknowledgements}
We thank Ashoka University for cluster time. The code and this manuscript were developed with the
help of AI assistants (Claude, Anthropic, and ChatGPT~6.2, OpenAI); the authors are responsible for all code and claims, and
the checks performed are those listed in \cref{sec:anatomy}.

\section*{Code}
The C source code of the programs used for the computations in this paper is in a public
repository \cite{malik2026code}, together with a Makefile that builds them. It contains the move
tables of the $16$ outer-block turns, the programs for the run of \cref{thm:20} and the computation
for $\tau$ (\cref{thm:tau}), the lower-bound searches, and two independently written programs that
recheck the upper and lower bounds.

\bibliographystyle{plainnat}
\begingroup\raggedright
\bibliography{references}
\endgroup

\end{document}